\documentclass{article}
\usepackage{graphicx}   
\usepackage{subcaption} 
\usepackage{pgffor}     
\usepackage{arxiv}
\usepackage{orcidlink}
\usepackage{pdflscape}
\usepackage[utf8]{inputenc} 
\usepackage[T1]{fontenc}    
\usepackage{hyperref}       
\usepackage{url}            
\usepackage{booktabs} 
\usepackage{longtable}
\usepackage{amsfonts}       
\usepackage{nicefrac}       
\usepackage{microtype}      
\usepackage{lipsum}
\usepackage{graphicx}
\usepackage{amsmath}
\usepackage{adjustbox}
\usepackage{xcolor}
\usepackage{multirow}
\graphicspath{ {./images/} }
\usepackage{placeins}
\usepackage[table]{xcolor}

\title{Robust Biomarker Recovery in Pathologically Distorted Non-Linear Cardiovascular Models}

\author{
Alex Thornton\\
    School of Computer Science,\\
    Insigneo Institute for in Silico Medicine,\\
    University of Sheffield, \\
    Sheffield, United Kingdom \\
    \And
 Daniel J. Taylor \\
    School of Medicine and Population Health,\\
    NIHR Sheffield Biomedical Research Centre,\\
    Insigneo Institute for in Silico Medicine,\\
    University of Sheffield, \\
    Sheffield, United Kingdom \\
    \And
 Ian Halliday \\
    School of Medicine and Population Health,\\
    NIHR Sheffield Biomedical Research Centre,\\
    Insigneo Institute for in Silico Medicine,\\
    University of Sheffield, \\
    Sheffield, United Kingdom \\
    \And  
Ning Wang \orcidlink{0009-0002-7253-0492}\\
    School of Computer Science,\\
    Insigneo Institute for in Silico Medicine,\\
    University of Sheffield, \\
    Sheffield, United Kingdom \\
    \And  
 Harry Saxton \orcidlink{0000-0001-7433-6154}\\
    Astellas Pharma Europe Ltd., 
    Addlestone\\
    United Kingdom\\
    \And
 Richard H. Clayton \orcidlink{0000-0002-8438-7518}\\
    School of Computer Science,\\
    Insigneo Institute for in Silico Medicine,\\
    University of Sheffield, \\
    Sheffield, United Kingdom \\
    \And
 Xu Xu \orcidlink{0000-0002-9721-9054}\\
    School of Computer Science,\\
    Insigneo Institute for in Silico Medicine,\\
    University of Sheffield, \\
    Sheffield, United Kingdom \\
    xu.xu@sheffield.ac.uk
}

\begin{document}
\maketitle
\begin{abstract}
Whilst patient-specific calibration is fundamental to the clinical utility of cardiovascular models, high-dimensional representations frequently suffer from poor parameter identifiability. We showcase a variant of the unscented Kalman filter, applying it to a problem of clinical interest to estimate physiological parameters and potentially important quantities.

Our proposed approach was first tested using an 18-parameter, two-chamber heart and circulation model across 1,000 synthetic pathophysiological profiles. Despite initial parameter perturbations exceeding 100\%, the fixed-window UKF (FW-UKF) algorithm recovered haemodynamic observables, such as stroke work, left ventricular systolic pressure, left ventricular end-diastolic pressure and left atrial pressure. To simulate physiological variability, the algorithm was further interrogated against 1,050 synthetic patient profiles across seven phenotypic archetypes, utilising a 33-parameter, four-chamber heart and circulation model. In this configuration, substantial distal parameter perturbations were introduced to the pulmonary and systemic circulations to assess the isolation of left-heart dynamics. Employing 30 Hz left-heart volumetric magnetic resonance imaging and systolic and diastolic cuff pressure recordings, the algorithm targeted left-ventricle elastance biomarkers governing systolic and diastolic function.

The FW-UKF approach presented in this study maintains biomarker accuracy even when parameters in the pulmonary circulation are distorted by over 100\%. We demonstrated a categorisation accuracy of 97\% for left ventricular contractility and 83\% for stiffness. By isolating targeted clinical features, this methodology establishes a computational foundation for integrating model-derived elastance into the prognostic stratification of cardiovascular disease. We then show how the result for left ventricular contractility holds in excess of $\mathcal{N}(0, 10)$ of (mmHg, ml) of measurement noise.
\end{abstract}


\section{Introduction}
\label{sec:intro v2}

Cardiovascular digital twins offer immense potential for patient-specific medicine, yet their clinical application is fundamentally constrained by the inverse problem \cite{tarantola2005inverse, niederer2026digital}. Recovering hidden mechanical parameters from sparse, noisy measurement data is a challenging and sometimes an ill-posed task, frequently leading to numerical divergence or non-unique solutions. Cardiovascular models are notoriously complex; even their simplest versions -- zero-dimensional (0D) models, are still highly non-linear systems and can contain over 30 parameters \cite{saxton2025uncertainty}.

The clinical environment exacerbates the difficulty of finding unique and accurate inverse solutions to these models. Non-invasive clinical observations like MRI, typically provide between 1 and 100 often correlated data points from a few measurements. Given that these 0D models often involve over 30 degrees of freedom in the input parameter space, the inverse problem remains inherently underdetermined, as the dimensionality of available measurements barely exceed the dimensionality of the parameter space. When a system is underdetermined, many plausible solutions could exist for parts of the model with respect to the available measurements during model calibration \cite{tarantola2005inverse}. The plurality of solutions most often occurs at sites distal to measurements and this can affect the interpretation of measurements and therefore the recovery of biomarkers or clinically useful information \cite{grein2026large}. There is therefore a need to isolate biomarkers at the site of interest from underdetermined compartments.  

This isolation of model parameters from distal dynamics is relevant when attempting to recover biomarkers of the cardiovascular system. For example, left ventricular elastances are indicators of left ventricular filling pressure (LVFP) and LVFP is used for the stratification of cardiovascular disease. However, the direct measurement of LVFP remains difficult because the clinical gold standard requires invasive heart catheterisation \cite{garg2022cardiac,andersen2017estimating}. The need for non-invasive assessment is underscored by the underlying physiology: lower filling pressures allow the ventricle to fill efficiently prior to contraction, whereas elevated LVFP is an indicator of cardiac dysfunction \cite{thomson2024risk}. The clinical value of non-invasive surrogates for LVFP is well-established; for instance, myocardial strain derived from speckle-tracking echocardiography provides a window into these dynamics \cite{cameli2016left, mandoli2020left}. We are motivated by the mechanical connections between these observations and heart chamber elastic parameters in the 0D models. The tracking of heart function biomarkers has already shown great promise related to hypotension during surgical procedures \cite{thiel2026bayesian}.  

There has been recent success in the synthetic recovery of biomarkers for large pulmonary circulation models. Tonini et al. successfully calibrated seven parameters of an 11-compartment model using eight discrete clinical measurements and a gradient-free correlation matrix calibration (CMC) method. They compared that to the popular Limited-memory Broyden–Fletcher–Goldfarb–Shanno with Bound constraints (L B-F-G-S B) algorithm, and then used a hybrid approach of the two \cite{tonini2025two}. The use of CMC was specifically to increase stability against the tendency of gradient methods to be trapped in local minima and it proved more stable than using L B-F-G-S B alone. Computationally, the above point-estimation methods take on the order of an hour to complete a single calibration \cite{tonini2025two, laubscher2023estimation}. However, they often lack the ability to handle the complicated uncertainty from measurement noise and model discrepancy, both of which are intrinsically important to clinical applications. Methods that provide a posterior, such as the family of Markov Chain Monte Carlo (MCMC)  are advocated by many in the community for this reason \cite{schiavazzi2017patient}. Though considered as reliable, their computations are often slow in higher dimensions, even with surrogate-based emulators \cite{thiel2026bayesian, richter2025bayesian}. 

The combination of rapid estimation, intrinsic measurement noise and system uncertainty handling has led researchers to adopt Kalman-filter-like methods, which possess strengths in the above areas by design \cite{canuto2020ensemble,saxton2023personalised, muller2018reduced,caiazzo2017assessment}. Kalman family methods have their own drawbacks, with researchers noting that they struggle with divergence either in high-dimensional spaces or with poor choices of initial conditions \cite{pant2014methodological,pant2017inverse}. Nonetheless, researchers have persisted in the development and application of Kalman family methods to the field of 0D cardiovascular modelling and calibration. The unscented Kalman filter (UKF) is particularly suitable for cardiovascular models as it is designed for estimation in highly non-linear systems \cite{wan2000unscented}, and its application has evolved over time. Moireau and Chapelle \cite{moireau2011reduced} first introduced the UKF to cardiovascular modelling for the purpose of parameter estimation. Pant et al. and Saxton et al. have carried the lineage on with a focus on 0D model applications \cite{saxton2023personalised,pant2014methodological,pant2017inverse}. The unscented Kalman inversion (UKI) is a variety for specifically estimating model parameters, introduced by Huang et al. It is a derivative-free way of solving inverse problems of parameters \cite{huang2021unscented}, this implementation is partially inspired by the UKI.

In this study, we introduce a shift in the UKF architecture, designed specifically for the data types which are clinically available, and the construction of this clinical problem.
As a foundational step, we first address the recovery of clinical haemodynamic biomarkers associated with systemic circulatory dysfunction. An 18-parameter model consisting of a two-chamber heart (i.e., the left ventricle and left atrium), coupled with a five-component RCRCR afterload, serves as the initial test environment. Then we present a complex 4-chamber cardiovascular circulation model, which is used to model explicit unrecoverable distortions in the pulmonary and systemic circulation. This is to test the ability of the filter to recover biomarkers that relate to the heart, in the case where there is structural unidentifiability that causes severe model mismatch.
The two cardiovascular models and their equations are presented in Section \ref{sec:method 0D Cardiovascular Models}. The clinical context for the challenge is then presented in Section \ref{sec: Methods Clinical Context}. The algorithmic implementation is presented in Section \ref{sec:application_ukf}. The methods section concludes with the synthetic cohort generation in Section \ref{sec:methods Synthetic Patient Cohort and Data Generation} and observation data generation in \ref{sec:Observational_data}. 
The results for the two-chamber and four-chamber models are presented in Sections \ref{sec:Results 18 parameter model whole section}\ and \ref{sec:Results Application to Recover the Left Heart Elastance Parameters of Personalise a 4-Chamber Cardiovascular Model results} respectively, followed by a discussion to provide context and limitations in Section \ref{sec: conclusion}.

\section{Methods and Materials}
This section details the setup of the two-chamber and four-chamber cardiovascular models, Section \ref{sec:method 0D Cardiovascular Models}. The clinical context behind the experimental design is described in Section \ref{sec: Methods Clinical Context}. The application of the algorithm is presented in Section \ref{sec:application_ukf}. To conclude this section, the methodology around the generation of synthetic cohorts is presented in Section \ref{sec:methods Synthetic Patient Cohort and Data Generation} and finally the observational data generation in Section \ref{sec:Observational_data}. 

\subsection{0D Cardiovascular Models}
\label{sec:method 0D Cardiovascular Models}

Mathematical models of the cardiovascular system are often highly resolved to effectively mimic the complex haemodynamics present in the human body and in the case of 0D models, this takes the form of many compartments. To make these models patient-specific, clinical measurements are often used for personalisation or model calibration. Models can contain a multiplicity of plausible parameter solutions, for a certain set of measurements. This multiplicity of solutions greatly affects the confidence of any subsequent predictions from the model. There are also many other considerations which must be taken into account for personalisation, such as correlations between measurements, and correlations between the errors of measurements (structural noise).

\begin{figure}[htbp]
    \centering
    \begin{subfigure}[b]{1\linewidth}
        \centering
        \includegraphics[width=\linewidth]{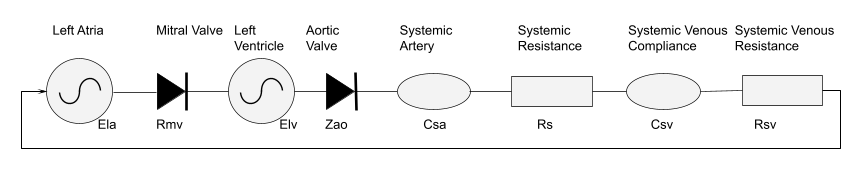}
        \caption{Schematic of the two-heart-chamber 18-parameter RCRCR cardiovascular model, illustrating the left atrium, left ventricle, and systemic lumped-parameter circulation. This will be used to generate 1000 synthetic patients to test the recovery of bulk haemodynamic indices, such as stroke work.}
        \label{fig:two_chamber_model}
    \end{subfigure}
   
    \begin{subfigure}[b]{1\linewidth}
        \centering
        \includegraphics[width=\linewidth]{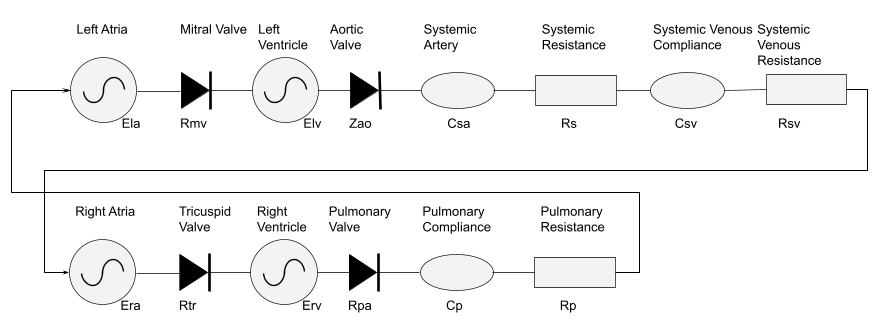}
        \caption{A 33-parameter four-heart-chamber and circulation model, used to formulate the unobservable dynamics in the pulmonary and systemic circulation, which affects the recovery of left heart biomarkers.}
        \label{fig:33p_4_chamber_model_schematic}
    \end{subfigure}

    \caption{Overview of the cardiovascular models used to evaluate heart function and systemic and pulmonary haemodynamics.}
    \label{fig:combined_cardiovascular_models}
\end{figure}

To show the efficacy of the FW-UKF in this clinical application we employed two models of different complexity. First, we presented a two-heart-chamber derivative of the RCRCR cardiovascular model (adapted from Comunale et al. \cite{comunale2021understanding}), comprising 18 parameters and four compartments: the left atrium (LA), left ventricle (LV), and systemic artery (SA) and systemic vein (SV) (see Figure \ref{fig:two_chamber_model}). Second, we introduced a more complex 0D four-heart-chamber model containing 33 parameters and seven compartments: LA, LV, SA, SV, right atrium (RA), right ventricle (RV), and pulmonary loop (PL) (see Figure \ref{fig:33p_4_chamber_model_schematic}). This model extends the electrical analogue frameworks common in the literature \cite{comunale2021understanding} to include both the systemic and pulmonary circuits, alongside the active dynamics of all four cardiac chambers. Full description of the parameters used in both models is in Table \ref{tab:side_by_side_parameters}.

The two-chamber and four-chamber models contain four and seven internal state variables $\mathbf{x}$, respectively, representing the volumes of each compartment. The dynamical systems are governed by a set of four and seven ordinary differential equations (ODEs), respectively, representing volume conservation across the various vascular and cardiac compartments. These two models also have a parameter vector $\mathbf{\theta}$ which is of size $18 \times 1$ and $33 \times 1$, respectively. For each passive compartment, the compliance parameter $C$ dictates the compartment's ability to store blood under pressure and the resistance parameter $R$, which dictates the instantaneous resistance to flow between compartments.

For the compartments that can actively pump (i.e. any heart chamber), a time-varying elastance function $E(t)$ is utilised to model the active contraction of the heart chamber and the instantaneous pressure applied by the walls at a given volume:
\begin{equation}
\label{eq:elastance}
E(t) = E_{min} + E_{diff} E_p(t),
\end{equation}
where $E_{diff}$ represents the active contractility (i.e., the difference between maximum and minimum elastance), $E_{min}$ denotes the passive diastolic stiffness (i.e., the minimum elastance), and $E_p(t)$ is a periodic scaling factor derived from the cardiac cycle timing parameters ($\tau_{es}, \tau_{ep}$), which represent peak systole and the end of the relaxation phase. For the atria, a phase shift parameter ($E_{shift}$) is introduced to account for the temporal offset of atrial contraction, relative to the ventricular cycle \cite{Stergiopulosetal1996}. The pressure $P(t)$ is given by equation (\ref{eq:pressure}), where $V_0$ represents the theoretical volume at zero pressure:
\begin{equation}
\label{eq:pressure}
P(t) = E(t) \big(V(t)-V_0\big).
\end{equation}
The valves are represented as simple diode functions that permit flow with resistance to pressure, once a positive pressure gradient exists across the valve. They do not permit regurgitation in this model. 

\begin{equation}
\label{eq:full_theta}
\mathbf{\theta} = [T, E_{diff,lv}, E_{min,lv}, V_{0,lv}, \dots, C_{p},R_{p}]^T.
\end{equation}

\begin{table}[!ht]
\centering
\small
\caption{{\bf Model parameters and units}}
\label{tab:side_by_side_parameters}
\begin{tabular}{lll lll}
\toprule
\multicolumn{3}{c}{\textbf{Shared Parameters (18- \& 33-Parameter Models)}} & \multicolumn{3}{c}{\textbf{Unique Parameters (33-Parameter Model Only)}} \\
\cmidrule(lr){1-3} \cmidrule(lr){4-6}
\textbf{Symbol} & \textbf{Description} & \textbf{Units} & \textbf{Symbol} & \textbf{Description} & \textbf{Units} \\
\midrule
$T$ & Cardiac cycle duration & $\text{s}$ & $E_{\text{diff,rv}}$ & RV elastance amplitude & $\text{mmHg}\cdot\text{mL}^{-1}$ \\
$E_{\text{diff,lv}}$ & LV elastance amplitude & $\text{mmHg}\cdot\text{mL}^{-1}$ & $E_{\text{min,rv}}$ & RV minimum elastance & $\text{mmHg}\cdot\text{mL}^{-1}$ \\
$E_{\text{min,lv}}$ & LV minimum elastance & $\text{mmHg}\cdot\text{mL}^{-1}$ & $V_{0,\text{rv}}$ & RV unstressed volume & $\text{mL}$ \\
$V_{0,\text{lv}}$ & LV unstressed volume & $\text{mL}$ & $T_{\text{es,rv}}$ & Time to peak RV elastance & $\text{s}$ \\
$T_{\text{es,lv}}$ & Time to peak LV elastance & $\text{s}$ & $T_{\text{ep,rv}}$ & Active RV contraction duration & $\text{s}$ \\
$T_{\text{ep,lv}}$ & Active LV contraction duration & $\text{s}$ & $E_{\text{diff,ra}}$ & RA elastance amplitude & $\text{mmHg}\cdot\text{mL}^{-1}$ \\
$E_{\text{diff,la}}$ & LA elastance amplitude & $\text{mmHg}\cdot\text{mL}^{-1}$ & $E_{\text{min,ra}}$ & RA minimum elastance & $\text{mmHg}\cdot\text{mL}^{-1}$ \\
$E_{\text{min,la}}$ & LA minimum elastance & $\text{mmHg}\cdot\text{mL}^{-1}$ & $V_{0,\text{ra}}$ & RA unstressed volume & $\text{mL}$ \\
$V_{0,\text{la}}$ & LA unstressed volume & $\text{mL}$ & $T_{\text{es,ra}}$ & Time to peak RA elastance & $\text{s}$ \\
$T_{\text{es,la}}$ & Time to peak LA elastance & $\text{s}$ & $T_{\text{ep,ra}}$ & Active RA contraction duration & $\text{s}$ \\
$T_{\text{ep,la}}$ & Active LA contraction duration & $\text{s}$ & $E_{\text{shift,ra}}$ & RA activation phase shift fraction & $-$ \\
$E_{\text{shift,la}}$ & LA activation phase shift fraction & $-$ & $R_{\text{tv}}$ & Tricuspid valve resistance & $\text{mmHg}\cdot\text{s}\cdot\text{mL}^{-1}$ \\
$R_{\text{mv}}$ & Mitral valve resistance & $\text{mmHg}\cdot\text{s}\cdot\text{mL}^{-1}$ & $R_{\text{pv}}$ & Pulmonary valve resistance & $\text{mmHg}\cdot\text{s}\cdot\text{mL}^{-1}$ \\
$R_{\text{ao}}$ & Aortic valve impedance & $\text{mmHg}\cdot\text{s}\cdot\text{mL}^{-1}$ & $C_{\text{p}}$ & Pulmonary  compliance & $\text{mL}\cdot\text{mmHg}^{-1}$ \\
$C_{\text{sa}}$ & Systemic arterial compliance & $\text{mL}\cdot\text{mmHg}^{-1}$ & $R_{\text{p}}$ & Pulmonary resistance & $\text{mmHg}\cdot\text{s}\cdot\text{mL}^{-1}$ \\
$R_{\text{sys}}$ & Peripheral systemic resistance & $\text{mmHg}\cdot\text{s}\cdot\text{mL}^{-1}$ & -- & -- & -- \\
$C_{\text{sv}}$ & Systemic venous compliance & $\text{mL}\cdot\text{mmHg}^{-1}$ & -- & -- & -- \\
$R_{\text{sv}}$ & Systemic venous resistance & $\text{mmHg}\cdot\text{s}\cdot\text{mL}^{-1}$ & -- & -- & -- \\
\bottomrule
\end{tabular}
\end{table}

The observational data are the same for both models: 30Hz left ventricle and left atrial volumes from MRI with systolic/diastolic brachial cuff pressure \cite{chuang2000importance}. All observations include $\mathcal{N}(0, 2)$ (mmHg, ml) additive Gaussian measurement noise, the detail of which will be described in Section \ref{sec:Observational_data}. 

\subsection{Clinical Context and Motivation}
\label{sec: Methods Clinical Context}

Clinical measurements are primarily collected for diagnostic assessment rather than parameter identification in mathematical models, yielding data that is inherently sparse and noisy. Clinicians must weigh diagnostic efficacy against patient safety and economic constraints. Invasive catheter-based procedures allow invasive pressure measurement which facilitate pressure-volume loop construction. However, investigations are often expensive, time-consuming and carry a non-negligible patient risk. Non-invasive alternatives, such as cardiovascular magnetic resonance (CMR), resolve geometry, volume, and flow, but do not directly measure pressure. Routine metrics like brachial cuff pressure are inexpensive but do not consistently accord with left ventricular pressures due to variable trans-valvular pressure gradients. 

In addition to data sparsity, parameter estimation is hampered by observational and structural uncertainties. Clinical datasets exhibit measurement noise, temporal latency between observations and model evaluations, and correlated noise profiles—such as motion or imaging-plane artefacts in scanning modalities. Furthermore, temporal waveform data contain strong correlations which can make integration in to parameter estimation techniques difficult. 

Despite these limitations, model-derived parameters function as a potentially valuable biomarker for clinical decision support, risk stratification, and real-time treatment planning \cite{thiel2026bayesian}. To achieve clinical translation, parameter estimation algorithms must satisfy these operational constraints: they must be computationally fast, resilient to measurement noise, robust to initial parameter conditions, accurate in estimation, and capable of generalising across diverse clinical phenotypes \cite{thiel2026bayesian}.

\subsubsection{Application of the FW-UKF to Cardiovascular Models}
\label{sec:application_ukf}

The architecture was modified to accommodate the types of clinical data available for cardiovascular modelling for the purpose of recovering potential biomarkers. The practical implementation of the FW-UKF follows a structured recursive pipeline, designed to navigate the high-dimensional parameter spaces of the heart and circulation models shown in Section \ref{sec:method 0D Cardiovascular Models}. The mathematical steps of the FW-UKF are shown in Appendix \ref{appendix} and the implementation process is summarised as the following stages:

\begin{enumerate}

    \item \textbf{Cessation of states assimilation:} This problem is a closed-loop, 0D model ran to steady state conditions (converged periodic solutions). Therefore we only degrees of freedom are the parameters and initial conditions, hence we eliminate active state tracking. We select a fixed observation window of temporal length $\tau_k$ where the numerical solution has reached a stable haemodynamic state (i.e., $t\rightarrow t+\tau_k$), to perform the prediction and correction steps of the UKF iteration. For every iteration of the FW-UKF, the numerical solution of the model is explicitly re-calculated from $t=0$ using the updated parameter set from the previous iteration. This ensures consistency throughout the estimation iterations and prevents transient state estimation errors from corrupting parameter updates.
    
    \item {\textbf{Initialisation of the Parameter Vector and Covariance:}}
The estimation process commences with the definition of the initial parameter mean $\hat{\mathbf{\theta}}_0 = E(\mathbf{\theta})_0$ and the initial error covariance matrix $\mathbf{P}_{\tilde{\theta} \tilde{\theta}, 0}$. Here, the parameter vector $\mathbf{\theta}$ is not augmented with states; instead, it contains only the physiological parameters. $\mathbf{P}_{\tilde{\theta }\tilde{\theta}, 0}$ is initialised as a diagonal matrix, where the variances are scaled to reflect the expected physiological range of each parameter.

    \item {\textbf{Sigma Point Propagation:}}
 A set of $2p+1$ sigma points is generated using a Cholesky decomposition of the covariance matrix, where $p$ is the size of the parameter vector. These points represent a deterministic sampling of the parameter manifold~\cite{julier2004unscented, wan2000unscented}. Each sigma point is passed to the ODE solver (in our case studies, implemented in Julia), which integrates the model equations over a window of sufficient temporal length until the system reaches the haemodynamic steady state. 

    \item{\textbf{Observation Mapping and Prediction:}}
Each parameter sigma point creates a state vector and then a measurement function transforms the state vector into the format of clinical observations and produces the predicted observation vector $\mathbf{\mathcal{Y}}_{i, j}$. In the case studies presented here, this means extracting the simulated left-ventricular and left-atrial volumes at 30~Hz as well as systolic and diastolic systemic arterial pressures. These predictions are then compared against the synthetic ground-truth dataset (i.e., the ``clinical observations''). 

    \item {\textbf{Recovery of the Target Biomarkers:}}
The algorithm still retains its recursive nature and the posterior of the parameter distribution is continuously updated through the process of creating sigma points, constructing the Kalman gain, comparing prediction to the observation and enhancing the posterior mean of the target parameters. To prevent parameter sloppiness from causing the estimates to diverge outside of clinically realistic bounds, parameter minimum and maximum values were capped. These values are detailed in the appendix \ref{appendix}. For expediency, the recursive process of sigma point propagation and update is done 6 times per sample. 

\end{enumerate}

\subsubsection{Change of Architecture}
\label{sec:Change of Architecture}
\begin{figure}[!ht]
    \centering
    \includegraphics[width=0.5\textwidth]{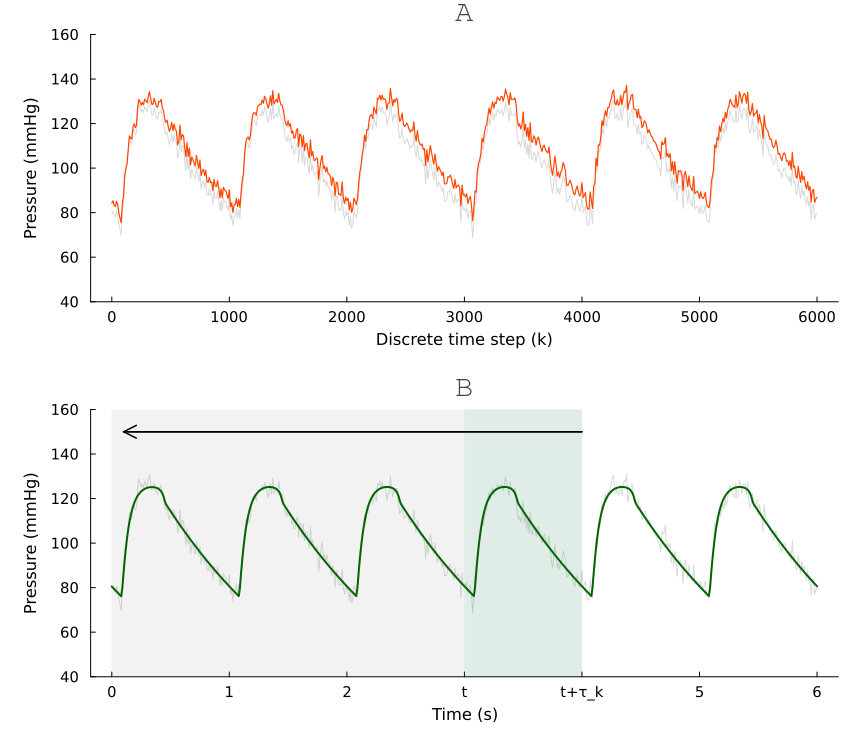}
    \caption{{\bf Comparison of Data Assimilation Architectures for Cardiovascular Parameter Estimation.} 
    (A) {\bf Original UKF architecture for instantaneous state tracking:} Operating at a high frequency, the filter performs state tracking at each time step.
    (B) {\bf FW-UKF architecture:} The model is solved (for the entire grey region) until it reaches a stable haemodynamic cycle (green region). Data assimilation is restricted to a fixed observation window $[t, t+\tau_k]$ shown in green. After each update cycle, the parameter vector $\theta$ is adjusted and the entire numerical solution is re-initialised from $t=0$ (see the black arrow).} 
    \label{fig:architecture_comparison}
\end{figure}

\FloatBarrier

\subsection{Synthetic Patient Cohort and Data Generation}
\label{sec:methods Synthetic Patient Cohort and Data Generation}

To evaluate the FW-UKF, we generated a cohort of virtual patients. The synthetic patient generation uses phenotypes to model the parameter dependencies inherent within pathophysiology. We define a tiered parameter reconstruction approach where a patient-specific parameter vector $\mathbf{p}_{sim}$ is derived from a healthy baseline $\mathbf{p}_{base}$ via a basis matrix of clinical phenotypes:

\begin{equation}
\label{Phenotype_basis_equation}
\mathbf{p}_{sim} = \mathbf{p}_{base} \odot (\mathbf{1} + \mathbf{M}_{basis}\mathbf{w} + \mathbf{\delta}),
\end{equation}

where $\odot$ denotes the element-wise (Hadamard) product. Here, $\mathbf{w}$ represents the weighting of specific clinical phenotypes, for example, heart failure preserved ejection fraction (HFpEF), heart failure reduced ejection fraction (HFrEF), or systemic hypertension), $\mathbf{M}_{basis}$ is a basis matrix defining the percentage change each phenotype imposes on the parameter set, $\mathbf{\delta}$ represents stochastic individual noise ($\delta_i \sim \mathcal{N}(0, 0.05)$) to simulate inter-patient variability, and $\mathbf{1}$ denotes a column vector of all $1$s.

\subsubsection{Stochastic Sampling and Stability Validation}
Each phenotype was generated as a separate cohort: 250 patients per phenotype for the 18-parameter model and 150 for the 33-parameter model. For each patient the phenotype weight $w$ was drawn from $\mathcal{U}(0.5, 1.0)$ (33-parameter model) or from $\mathcal{N}(0.75, 0.25)$ clipped to $[0.5, 1.0]$ (18-parameter model), and every non-timing parameter received independent noise $\delta \sim \mathcal{N}(0, 0.05^2)$; the timing parameters other than the atrial phase shifts were not perturbed. This ensures that every patient has both random variability as well as pathophysiological direction. The cohort contains clear clusters of severe pathophysiology, with parameters frequently diverging by over 100\% from the normal baseline.

Haemodynamic properties for both model configurations, including aortic pressure and stroke work which are detailed in the tables below. Stroke work is defined in Equation~\eqref{eq:stroke_work}. For the 18-parameter model, Table \ref{tab:2 chamber model phenotype w=1} presents the properties of an archetypal severe case, while Table \ref{tab:cohort_characteristics} summarises the mean characteristics of a cohort spanning moderate to extreme disease severity. Correspondingly, for the 33-parameter model, Table \ref{tab:33p model characteristics of severe patient} details the individual severe phenotype, and Table \ref{tab:33p model characteristics of cohort} outlines the overall cohort characteristics.

\begin{equation}
\label{eq:stroke_work}
\text{SW} = \left| \sum_{i=1}^{N-1} P_i \Delta V_i \right|,
\end{equation}

\noindent
where $P_i$ is the left ventricular pressure at step $i$, and $\Delta V_i = V_{i+1} - V_i$ is the volume change between consecutive time points.

\FloatBarrier
\subsubsection{Phenotypic Construction and Bulk Properties 18 Parameter model}
\label{sec: Methods Phenotypic Construction and Bulk Properties 18 Parameter model}
Recall Eq.~(\ref{Phenotype_basis_equation}) for clinical phenotype generation, here we have $\mathbf{w} \in \mathbb{R}^{3}$ denoting the weighting of phenotypes systemic hypertension, HFpEF and HFrEF, $\mathbf{M}_{basis} \in \mathbb{R}^{18 \times 3}$, and $\mathbf{\delta} \in \mathbb{R}^{18}$. The three phenotypes are explained in the following bullet points:

\begin{itemize}
    \item \textbf{Normal Baseline:} represents a physiological state with healthy ventricular-vascular coupling and no underlying pathophysiological correlations, i.e., $\mathbf{p}_{base}$. 
    \item \textbf{Systemic Hypertension (HTN):} the compensated state models concentric hypertrophy. The ventricle becomes hyper-contractile to maintain stroke volume against substantial afterload.
    \item \textbf{HFpEF:} represents systolic failure via isolated diastolic stiffening with restricted filling.
    \item \textbf{HFrEF:} represents systolic failure via eccentric dilatation.
\end{itemize}

Tables~\ref{tab:2 chamber model phenotype w=1} and~\ref{tab:cohort_characteristics} present the haemodynamic properties of the four phenotypes of the 18-parameter model. Each of the three pathophysiological phenotypes is uniquely distinguishable by a key characteristic: systemic hypertension presents with high left-ventricular pressure, heart failure with preserved ejection fraction with high left atrial pressure, and heart failure with reduced ejection fraction with a lowered ejection fraction.

\begin{table}[htbp]
    \centering
    \caption{\textbf{Archetypal patient with severe disease.} These values represent the ``pure'' clinical phenotypes (i.e., $w_i=1$, for $i=1,2,3$ denoting systemic HTN, HFpEF and HFrEF, respectively, $\mathbf{\delta}=\mathbf{0}$) that define the maximum theoretical divergence for the algorithm. These profiles establish the range of haemodynamic targets—from healthy norms to severe hypertensive and heart failure states. The table displays values for; Systolic/ Diastolic (Sys/Dia) Aortic Pressure (AoP), Left Ventricular Pressure (LVP), End diastolic Pressure (EDP), Left Atrial Pressure (LAP), Stroke Volume (SV), Ejection Fraction (EF) and Stroke Work.}
    \label{tab:2 chamber model phenotype w=1}
    \small
    \begin{tabular}{l c c c c c c}
        \toprule
        \textbf{Phenotype} & \textbf{AoP (Sys/Dia)} & \textbf{LVP (Peak/EDP)} & \textbf{LAP Mean} & \textbf{SV} & \textbf{EF} & \textbf{Stroke Work} \\
        & (mmHg) & (mmHg) & (mmHg) & (mL) & (\%) & (mmHg$\cdot$mL) \\
        \midrule
        Normal Baseline      & 121/79 & 122/8 & 7.7 & 74 & 59 & 7433 \\
        Systemic HTN    & 237/150 & 238/10 & 9.4 & 101 & 64 & 19869 \\
        HFpEF                & 123/90 & 124/22 & 19.0 & 71 & 67 & 6758 \\
        HFrEF                & 68/51 & 68/16 & 13.5 & 40 & 15 & 1909 \\
        \bottomrule
    \end{tabular}
\end{table}

\begin{table}[htbp]

    \centering
    \caption{\textbf{Simulated patient cohort baseline characteristics ($N=1000$)}. Disease severity was sampled uniformly $w_i \sim \mathcal{U}(0.5, 1.0)$, where all 18 parameters were perturbed by adding zero-mean Gaussian noise with a standard deviation equal to 5\% of their baseline values. Values below are presented as mean (standard deviation). This represents a high-dimensional challenge for the FW-UKF.}
    
    \label{tab:cohort_characteristics}
    \resizebox{\textwidth}{!}{%
    \begin{tabular}{l c c c c c c}
        \toprule
        \textbf{Phenotype} & \textbf{AoP (Sys/Dia)} & \textbf{LVP (Peak/EDP)} & \textbf{LAP Mean} & \textbf{SV} & \textbf{EF} & \textbf{Stroke Work} \\
        & (mmHg) & (mmHg) & (mmHg) & (mL) & (\%) & (mmHg$\cdot$mL) \\
        \midrule
        Normal Baseline      & 120 (5) / 79 (4) & 121 (5) / 8 (0) & 7.7 (0.3) & 74 (3) & 59 (1) & 7386 (555) \\
        Systemic HTN    & 198 (25) / 128 (14) & 199 (25) / 10 (1) & 8.8 (0.6) & 92 (6) & 63 (1) & 15327 (2867) \\
        HFpEF                & 117 (6) / 84 (6) & 118 (6) / 18 (3) & 15.7 (2.4) & 68 (4) & 65 (2) & 6345 (617) \\
        HFrEF                & 87 (14) / 63 (9) & 88 (14) / 13 (2) & 11.3 (1.6) & 55 (11) & 26 (8) & 3859 (1398) \\
        \bottomrule
    \end{tabular}%
    }
\end{table}
\FloatBarrier

\subsubsection{Phenotypic Construction and Bulk Properties 33 Parameter model}

Similar as in Section~\ref{sec: Methods Phenotypic Construction and Bulk Properties 18 Parameter model}, we now have $\mathbf{w} \in \mathbb{R}^{6}$ denoting the weighting of phenotypes; pre-capillary pulmonary hypertension, post-capillary pulmonary hypertension, right ventricular failure, systemic hypertension, HFpEF and HFrEF, $\mathbf{M}_{basis} \in \mathbb{R}^{33 \times 6}$, and $\mathbf{\delta} \in \mathbb{R}^{33}$. The six phenotypes are explained in the following bullet points:

\begin{itemize}
    \item \textbf{Normal Baseline:} represents a physiological state with healthy ventricular-vascular coupling and no underlying pathophysiological correlations, i.e., $\mathbf{p}_{base}$.
    \item \textbf{Pre-Capillary Pulmonary Hypertension (PH):} characterised by elevated pulmonary vascular resistance (pre-capillary) driving right-heart strain.
    \item \textbf{Post-Capillary PH:} characterised by elevated left-sided filling pressures propagating backwards (post-capillary), driving right-heart strain.
    \item \textbf{Right Ventricular (RV) Failure:} models isolated right-sided systolic dysfunction and subsequent systemic venous congestion.
    \item \textbf{HFrEF:} representing systolic failure via eccentric dilatation.
    \item \textbf{Systemic HTN:} the compensated state models concentric hypertrophy. The ventricle becomes hyper-contractile to maintain stroke volume against substantial afterload.
     \item \textbf{HFpEF:} representing systolic failure via isolated diastolic stiffening with restricted filling.
\end{itemize}

Tables~\ref{tab:33p model characteristics of severe patient} and~\ref{tab:33p model characteristics of cohort} present the haemodynamic properties of the seven phenotypes derived from the 33-parameter model. Both pulmonary hypertension phenotypes exhibit raised pulmonary artery pressure, with the post-capillary subtype additionally presenting elevated pulmonary capillary wedge pressure. Systemic hypertension is characterised by increased left-ventricular pressure, whereas right ventricular failure displays lower stroke work and pulmonary arterial pressure despite a normal left ventricular ejection fraction. Finally, heart failure with reduced ejection fraction exhibits a characteristically low ejection fraction, while heart failure with preserved ejection fraction presents elevated pulmonary capillary wedge pressure alongside otherwise preserved haemodynamics.

\begin{table}[htbp]\centering\small
\caption{\textbf{Archetypal patient with severe disease.} These values represent the ``pure'' clinical phenotypes used as the basis for synthetic data generation (i.e., $w=1, \delta=0$). By defining these extreme pathological boundaries—ranging from isolated pulmonary hypertension to complex heart failure states—we establish the ground-truth physiological constraints that the algorithm must navigate during the recovery process. The table displays values for; Aortic Pressure (AoP), Pulmonary Artery Pressure (PAP), Pulmonary Capillary Wedge Pressure (PCWP), Left Ventricular Pressure (LVP), Stroke Volume (SV), Ejection Fraction (EF) and Stroke Work. }

\label{tab:33p model characteristics of severe patient}
\begin{tabular}{l c c c c c c c}
\toprule \textbf{Phenotype} & \textbf{AoP (S/D)} & \textbf{PAP (S/D)} & \textbf{PCWP} & \textbf{LVP (P/E)} & \textbf{SV} & \textbf{EF (\%)} & \textbf{SW} \\ \midrule
Normal          & 116/75 & 24/14 & 8.3 & 117/9 & 74 & 60 & 7065 \\
Pre-Cap PH      & 75/48 & 90/76 & 5.3 & 75/6 & 47 & 57 & 2892 \\
Post-Cap PH     & 81/53 & 50/37 & 15.1 & 81/17 & 51 & 55 & 2952 \\
RV Failure      & 76/49 & 15/9 & 5.2 & 76/6 & 47 & 57 & 2900 \\
HFrEF           & 82/59 & 22/17 & 14.2 & 82/17 & 39 & 18 & 2256 \\
Systemic. HTN       & 243/133 & 25/14 & 8.2 & 244/9 & 80 & 62 & 15561 \\
HFpEF           & 127/89 & 35/28 & 24.9 & 127/28 & 47 & 53 & 4232 \\
\bottomrule \end{tabular} \end{table}

\begin{table}[htbp]\centering\small
\caption{\textbf{Characteristics of the simulated 4-chamber patient cohort ($N=1050$).} This dataset incorporates Gaussian parameter variability of 5\% to simulate inter-patient variability, serving as a proxy for \textit{in vivo} diversity. The preservation of distinct haemodynamic trends (Mean $\pm$ SD) across phenotypes, despite overlapping standard deviations. Data presented as Mean (Standard Deviation).}

\label{tab:33p model characteristics of cohort}
\begin{tabular}{l c c c c c c c}
\toprule \textbf{Phenotype} & \textbf{AoP (S/D)} & \textbf{PAP (S/D)} & \textbf{PCWP} & \textbf{LVP (P/E)} & \textbf{SV} & \textbf{EF (\%)} & \textbf{SW} \\ \midrule
Normal          & 116/74 & 24/14 & 8.3(0.4) & 116/9 & 74(2) & 60(1) & 7002(427) \\
Pre-Cap PH      & 77/50 & 75/63 & 5.5(0.3) & 77/6 & 48(2) & 57(1) & 3047(289) \\
Post-Cap PH     & 86/56 & 43/32 & 13.4(1.0) & 87/15 & 54(3) & 56(2) & 3485(397) \\
RV Failure      & 95/61 & 19/11 & 6.7(0.8) & 95/7 & 60(7) & 58(1) & 4694(1050) \\
HFrEF           & 107/75 & 23/15 & 11.3(1.3) & 108/13 & 55(8) & 32(8) & 4716(1216) \\
Systemic HTN       & 201/120 & 24/14 & 8.1(0.4) & 201/9 & 78(3) & 62(1) & 12693(1713) \\
HFpEF           & 123/85 & 32/25 & 21.4(2.0) & 123/24 & 52(3) & 55(1) & 4652(338) \\
\bottomrule \end{tabular} \end{table}

\FloatBarrier

\subsection{The Observation Input Data}
\label{sec:Observational_data}
The observation vector $\mathbf{y} \in \mathbb{R}^a$ is constructed from synthetic 30 Hz MRI left ventricle and atrium volume replicas and 2 Hz brachial pressure measurements. The measurements have randomly associated Gaussian noise (0.0, 2 (mmHg, ml)) as a proxy for clinical instrument noise, we admit however this is less than typical MRI noise, we show the recovery of parameters at higher levels of measurement noise in Section \ref{sec:Results Application to Recover the Left Heart Elastance Parameters of Personalise a 4-Chamber Cardiovascular Model results}.

\section{Results}

\subsection{Application to a Two-Chamber Model to Recover Stroke Work}
\label{sec:Results 18 parameter model whole section}

The performance of the FW-UKF in tracking these pathophysiological perturbations is detailed in Table \ref{tab:18p biomarker_results}. Across three patient phenotypes, the algorithm successfully recovered SW, peak systolic pressure, and reduced the error in left LVEDP, and mean LAP in the phenotype where it is a significant marker of disease, HFpEF.

\begin{table}[htbp]
    \centering
    \caption{\textbf{Biomarker recovery accuracy across clinical phenotypes.} The comparison of percentage errors between the Initial Guess (IG) and the FW-UKF demonstrates phenotype-agnostic stability. Despite average initial errors of 49.8\% in hypertensive states, the FW-UKF consistently reduces absolute error for stroke work (SW), systolic pressure (sysP), and filling pressures (EDP/LAP) to low levels. This result confirms the algorithm's capacity to disentangle variables under large haemodynamic loading. Errors are presented in the form of `mean (standard error)' with the definition of standard error (SE) being: $\text{SE} = \frac{\sigma}{\sqrt{n}}$, where $\sigma$ is the sample standard deviation and $n$ is the sample size.}
    \label{tab:18p biomarker_results}
    \resizebox{\textwidth}{!}{%
    \begin{tabular}{l c c c c c c c c}
        \toprule
        \textbf{Phenotype} & \textbf{IG SW} & \textbf{UKF SW} & \textbf{IG Sys} & \textbf{UKF Sys} & \textbf{IG EDP} & \textbf{UKF EDP} & \textbf{IG LAP} & \textbf{UKF LAP} \\
         & (\%) & (\%) & (mmHg) & (mmHg) & (mmHg) & (mmHg) & (mmHg) & (mmHg) \\
        \midrule
        Normal Baseline      & 6.1 & 4.0 (0.19) & 3.7 (0.2) & 2.0 (0.1) & 0.3 (0.0) & 0.8 (0.0) & 0.2 (0.0) & 0.7 (0.0) \\
        Systemic HTN     & 49.8 & 3.0 (0.15) & 70.3 (1.4) & 2.6 (0.1) & 1.0 (0.0) & 1.0 (0.1) & 1.1 (0.0) & 0.8 (0.0) \\
        HFpEF                & 18.4 & 4.3 (0.20) & 5.4 (0.2) & 2.2 (0.1) & 8.4 (0.2) & 5.1 (0.1) & 7.3 (0.0) & 4.6 (0.0) \\
        HFrEF                & 185.4 & 18.8 (6.07) & 33.1 (0.9) & 2.5 (0.2) & 4.2 (0.1) & 2.5 (0.1) & 3.4 (0.0) & 2.7 (0.0) \\
        \bottomrule
    \end{tabular}%
    }
\end{table}

\begin{figure}[htbp]
     \centering
     \begin{subfigure}[b]{0.48\textwidth}
         \centering
         \includegraphics[width=\textwidth]{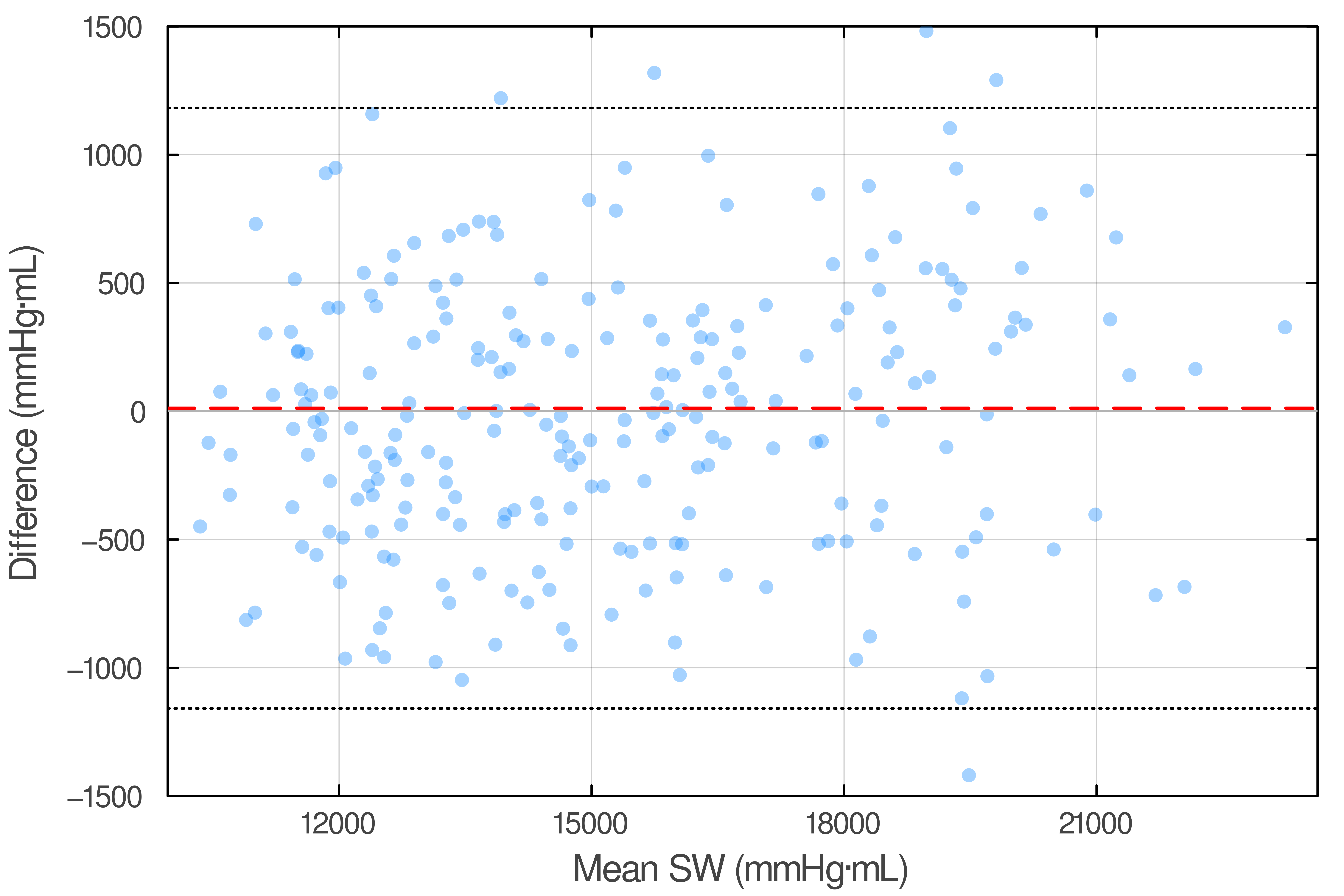}
         \caption{HTN: Stroke Work Agreement}
         \label{fig:ba_htn_sw}
     \end{subfigure}
     \hfill
     \begin{subfigure}[b]{0.48\textwidth}
         \centering
         \includegraphics[width=\textwidth]{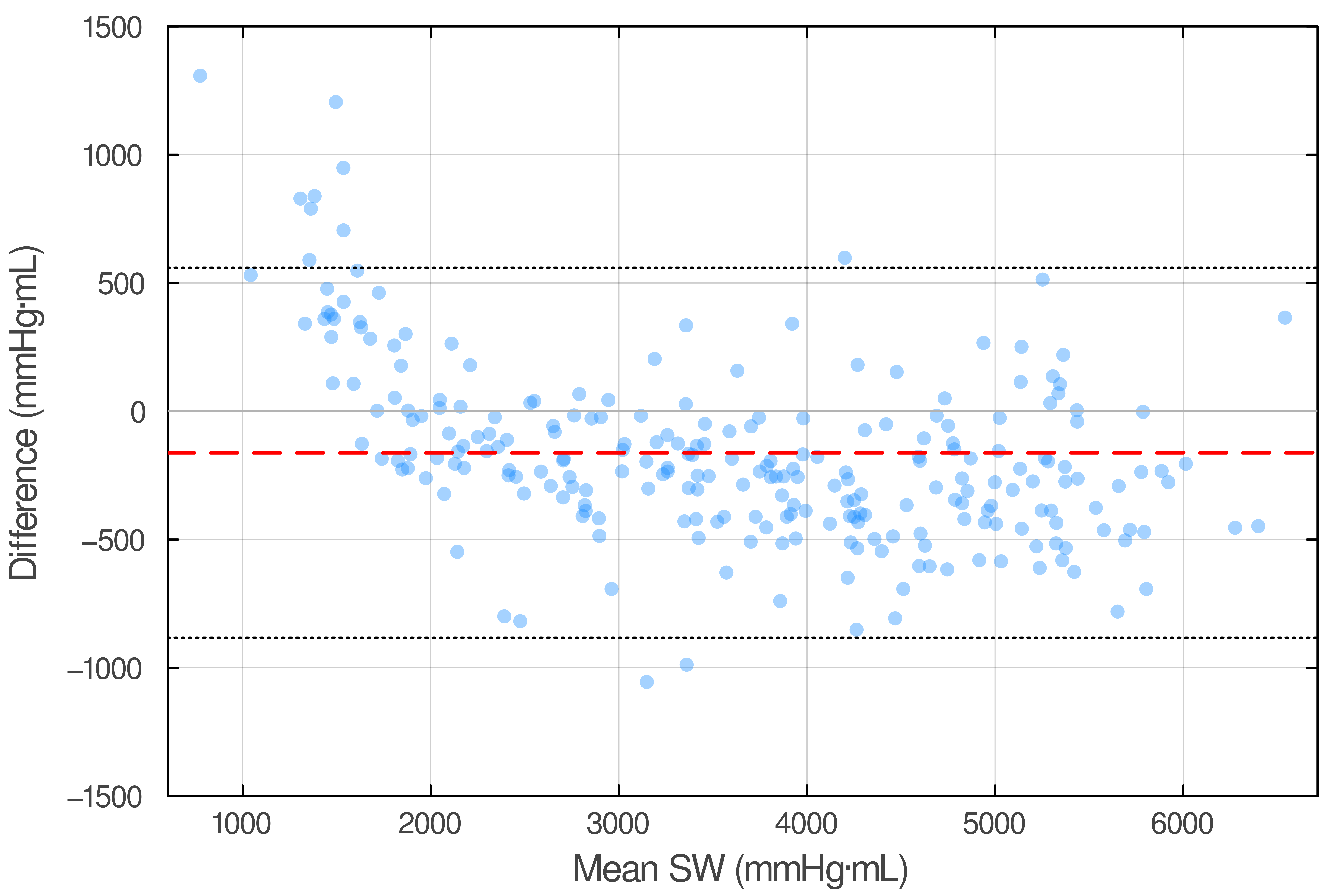}
         \caption{HFrEF: Stroke Work Agreement}
         \label{fig:ba_hfref_sw}
     \end{subfigure}
     
     \vspace{10pt} 

     \begin{subfigure}[b]{0.48\textwidth}
         \centering
         \includegraphics[width=\textwidth]{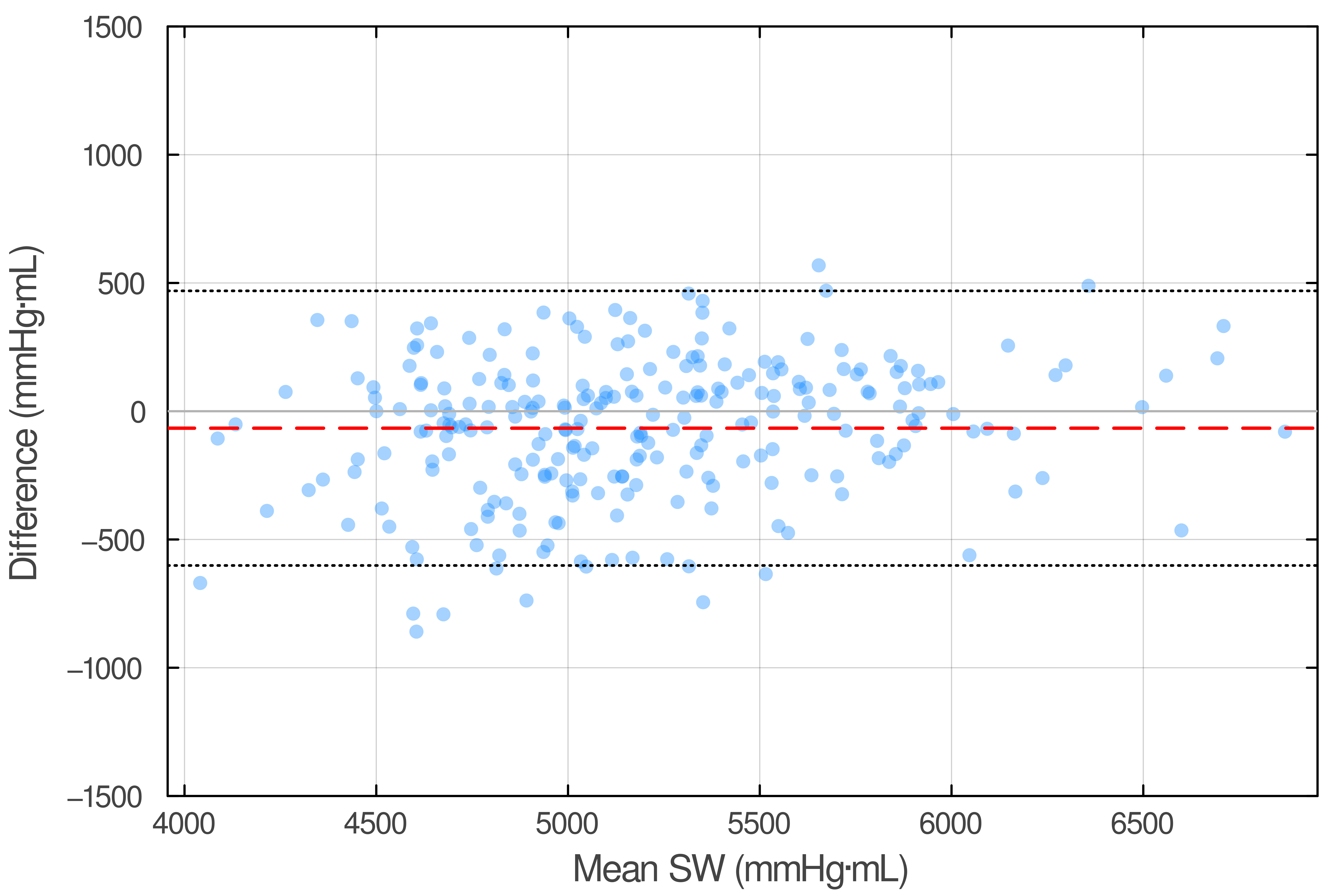}
         \caption{HFpEF: Stroke Work Agreement}
         \label{fig:ba_hfpef_sw}
     \end{subfigure}
     \hfill
     \begin{subfigure}[b]{0.48\textwidth}
         \centering
         \includegraphics[width=\textwidth]{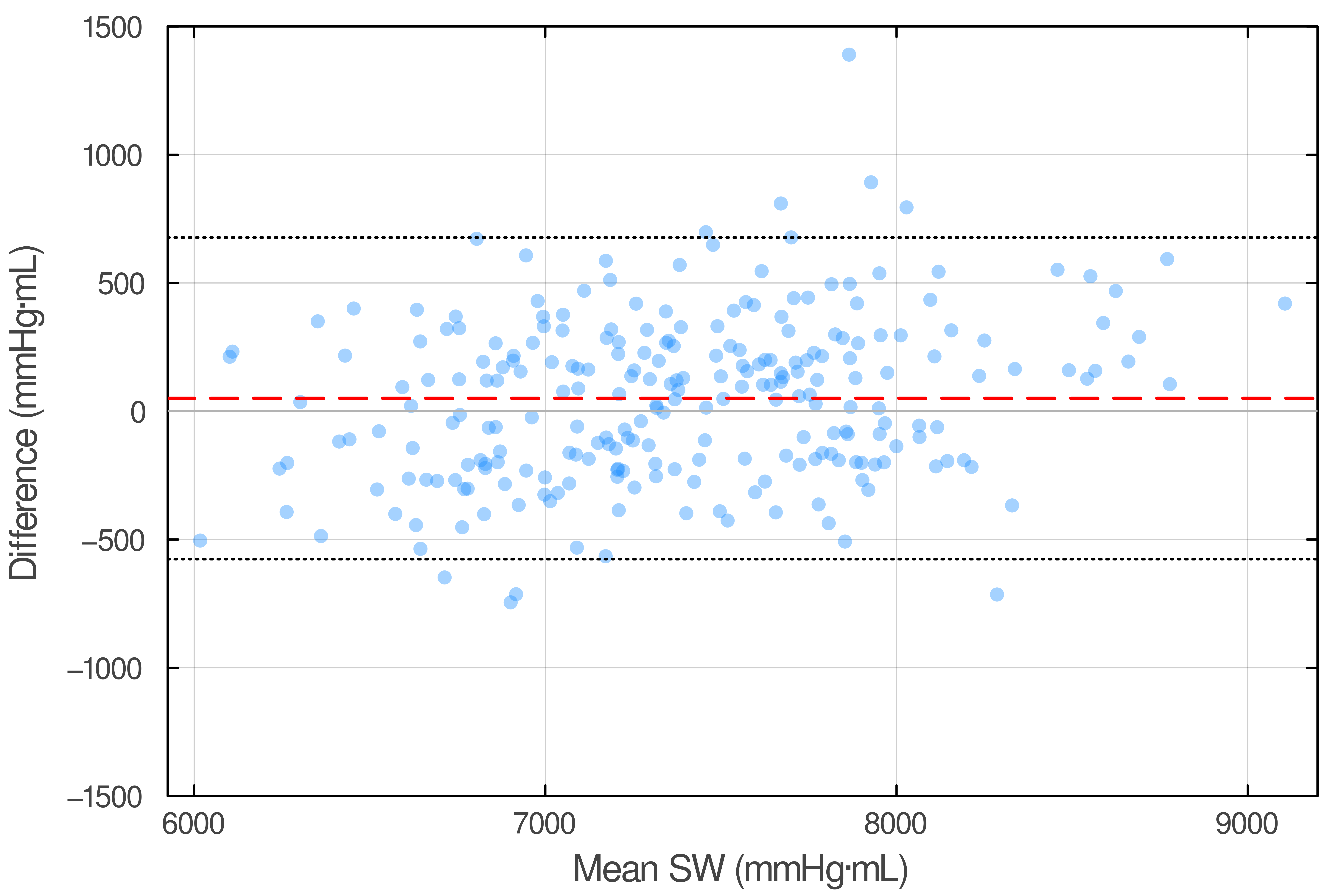}
         \caption{Normal: Stroke Work Agreement}
         \label{fig:ba_normal_sw}
     \end{subfigure}

        \caption{\textbf{Bland-Altman Analysis of Stroke Work Recovery.} Comparison between synthetic ground truth and FW-UKF estimates across 250 patients per phenotype. Dashed red lines indicate the mean bias, while dotted black lines denote the 95\% limits of agreement ($\pm 1.96$ SD).}
        \label{fig:bland_altman_grid_SW}
\end{figure}

An interesting clinical finding is the algorithm's phenotype-agnostic stability. The final error on the stroke work consistently converged to a narrow margin of 3\%--19\%, For instance, in the compensated hypertension cohort, the filter was initialised with a severe SW error of 49.8\%, yet successfully converged to 3\% with a SE of 0.15\%. Similarly, the initial guess yielded a large systolic pressure deviation of 70.3~mmHg in this cohort; the FW-UKF reduced this error to a clinically negligible 2.6~mmHg (SE: 0.1~mmHg). 
Figure \ref{fig:bland_altman_grid_SW} shows the agreement between predicted and actual stroke work for the three different phenotypes. The limits of agreement for the hypertension cohort $\approx \pm 1000\text{ mmHg}\cdot\text{mL}$ are within 10\% of the mean value of that cohort (15,300 $\text{mmHg}\cdot\text{mL}$). The limits of agreement for the HFpEF, HFrEF, and the normal baseline cohorts are $\approx \pm 500\text{ mmHg}\cdot\text{mL}$.

Furthermore, the filter demonstrated robust tracking of filling pressures, which are notoriously difficult to capture computationally in the presence of diastolic dysfunction \cite{nagueh2018non}. The filling pressure of the left ventricle is often a biomarker for HFpEF phenotype. In the HFpEF phenotype, initial estimates resulted in significant deviations in LVEDP (8.4~mmHg) and mean LAP (7.3~mmHg). The FW-UKF attenuated these absolute errors to 5.1~mmHg (SE: 0.1mmHg) and 4.6~mmHg (SE: 0.0mmHg), respectively, Table \ref{tab:18p biomarker_results}.

\subsection{Application to a 4-Chamber Cardiovascular Model to Recover the Left Heart Elastance Parameters}
\label{sec:Results Application to Recover the Left Heart Elastance Parameters of Personalise a 4-Chamber Cardiovascular Model results}

\begin{figure}[!ht]
    \centering
    \includegraphics[width=0.9\textwidth]{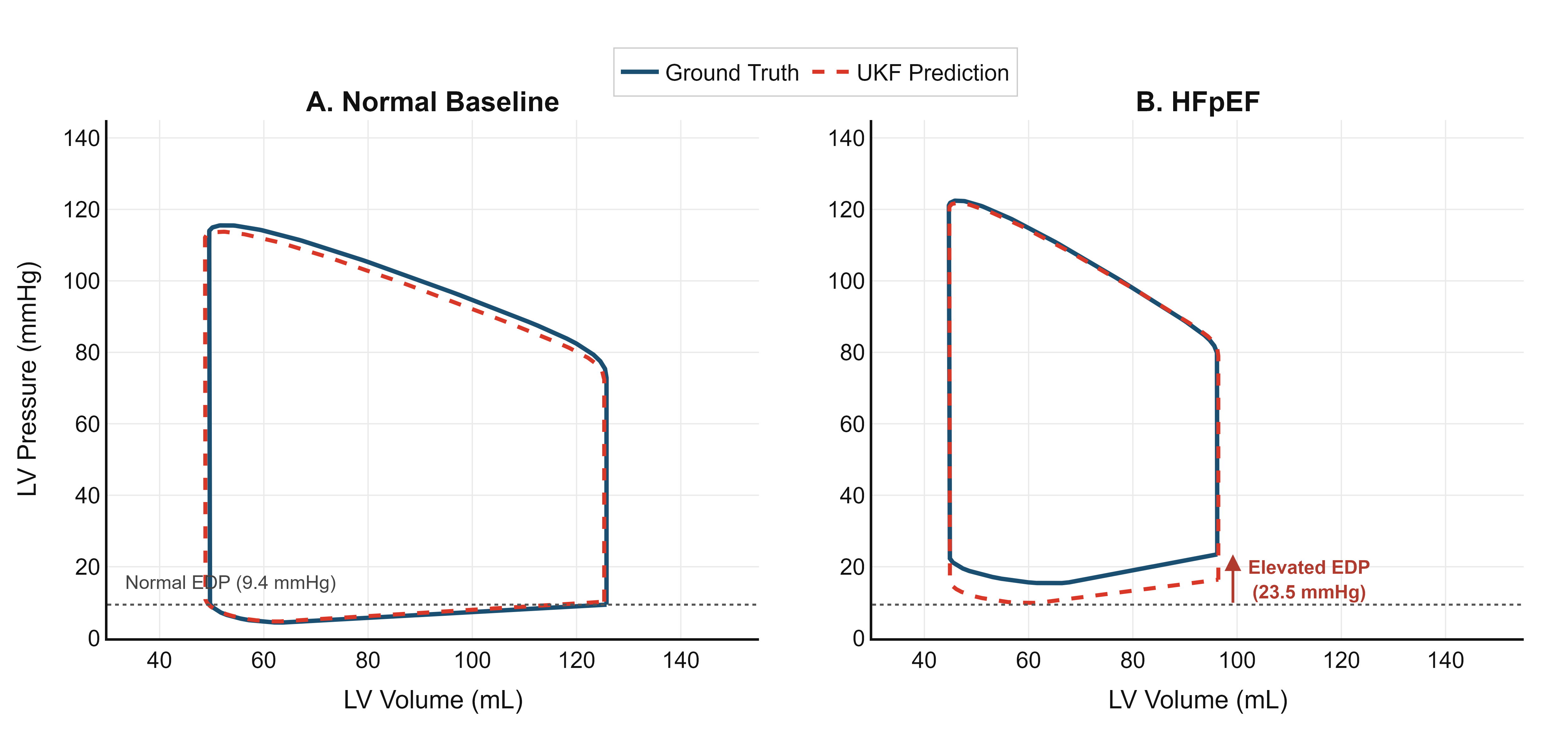}
    \caption{{\bf P-V loop prediction for the normal and HFpEF phenotypes.} The figure shows a selected run based on the average prediction performance of both phenotypes. The end-diastolic pressure prediction error is reduced by over 50\%. The runs were selected via medoid sampling method, to best represent an average case for both the phenotype and the prediction error. This was at 2 (mmHg, ml) of measurement noise.}
    \label{fig:P-V loops of left ventrical in 33p model ukf prediction}
\end{figure}

Table \ref{tab:33p biomarker_results} declares the recovered haemodynamic properties for the 33-parameter model. A significant reduction in stroke work error was achieved across all pathophysiological phenotypes. Stroke work error initially was over 100\% for the pulmonary hypertension phenotypes and this was reduced to less than 5\%. Stroke work error was reduced in all phenotypes below 8\%. 
Pressure predictions also showed consistent reduction in error across most phenotypes. Left ventricular pressure error decreased across all phenotypes. Similarly, left atrial pressure error was reduced in the phenotypes where it is considered a potential biomarker of disease, in pre-cap and post-cap PH and HFpEF. It increased slightly in the systemic hypertension and normal phenotypes where the initial guess error was already low. Figure \ref{fig:P-V loops of left ventrical in 33p model ukf prediction} illustrates the average P-V loop recovery across the normal and HFpEF phenotypes. The end-diastolic pressure prediction error is reduced by over 50\% from an average of 14.5 mmHg to an average of 6.0 mmHg in the HFpEF phenotype.

\begin{table}[htbp]
    \centering
    \caption{\textbf{Global performance summary across seven clinical phenotypes.} The results contrast the percentage error of the baseline Initial Guess (IG) with the FW-UKF. Despite high-dimensional interference and unmodelled distal pathology, FW-UKF consistently reduces error across key biomarkers: Stroke Work (SW), Systolic Pressure (Sys), End-Diastolic Pressure (EDP), and Left Atrial Pressure (LAP). This broad error reduction demonstrates the algorithm's capacity to isolate and recover local heart function from complex, global haemodynamic distortion. Errors are presented as Mean (Standard Error).}
    \label{tab:33p biomarker_results}
          \resizebox{\textwidth}{!}{%
    \begin{tabular}{l c c c c c c c c}
        \toprule
        \textbf{Phenotype} & \textbf{IG SW} & \textbf{UKF SW} & \textbf{IG Sys} & \textbf{UKF Sys} & \textbf{IG EDP} & \textbf{UKF EDP} & \textbf{IG LAP} & \textbf{UKF LAP} \\
         & (\%) & (\%) & (mmHg) & (mmHg) & (mmHg) & (mmHg) & (mmHg) & (mmHg) \\
        \midrule
        Normal Baseline      & 5.0 & 2.3 (0.14) & 3.8 (0.2) & 1.5 (0.1) & 0.4 (0.0) & 0.9 (0.1) & 0.3 (0.0) & 0.8 (0.0) \\
        Pre-Capillary PH     & 133.9 & 3.5 (0.20) & 39.7 (0.3) & 1.5 (0.1) & 3.2 (0.0) & 0.7 (0.1) & 2.8 (0.0) & 0.6 (0.0) \\
        Post-Capillary PH    & 105.5 & 4.7 (0.26) & 30.3 (0.4) & 1.6 (0.1) & 5.5 (0.1) & 3.1 (0.1) & 5.1 (0.0) & 2.7 (0.0) \\
        RV Failure           & 59.9 & 3.2 (0.20) & 21.9 (0.9) & 1.7 (0.1) & 1.8 (0.1) & 0.9 (0.1) & 1.6 (0.0) & 0.8 (0.0) \\
        HFrEF                & 62.6 & 4.1 (0.31) & 11.1 (0.8) & 1.6 (0.1) & 3.6 (0.1) & 2.6 (0.2) & 3.0 (0.0) & 2.2 (0.0) \\
        Systemic HTN      & 43.3 & 3.0 (0.45) & 84.2 (2.0) & 8.7 (2.8) & 0.5 (0.0) & 2.2 (0.3) & 0.4 (0.0) & 2.0 (0.0) \\
        HFpEF                & 52.7 & 7.2 (0.36) & 6.6 (0.3) & 1.6 (0.1) & 14.5 (0.2) & 6.0 (0.2) & 13.1 (0.0) & 5.4 (0.0) \\
        \bottomrule
    \end{tabular}%
    }
\end{table}

\begin{figure}[htbp]
     \centering
     \begin{subfigure}[b]{0.48\textwidth}
          \centering
          \includegraphics[width=\textwidth]{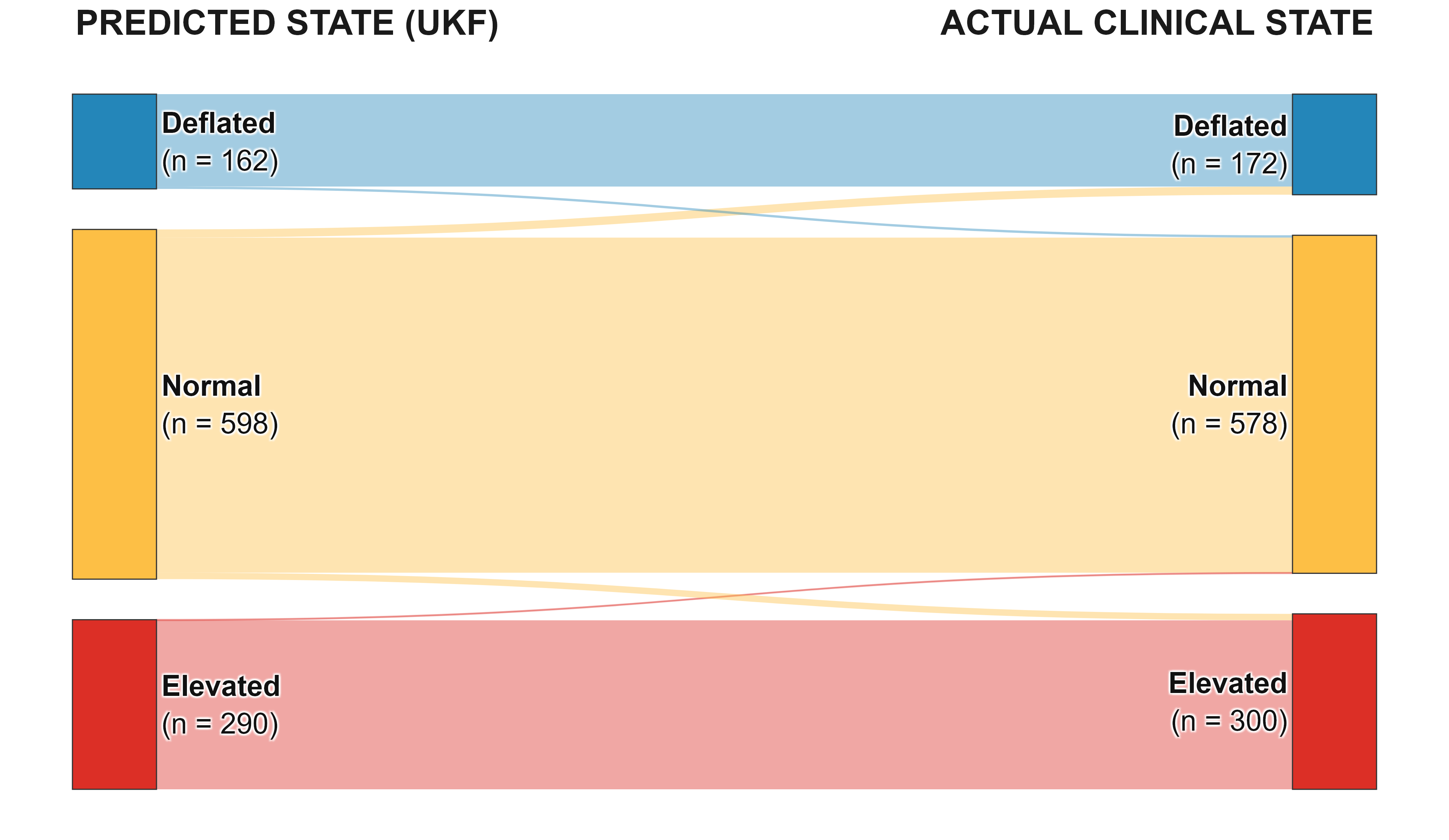}
          \caption{LV Contractility ($Elv_{diff}$)}
          \label{fig:LV_ediff_aluvial_plot}
     \end{subfigure}
     \hfill
     \begin{subfigure}[b]{0.48\textwidth}
          \centering
          \includegraphics[width=\textwidth]{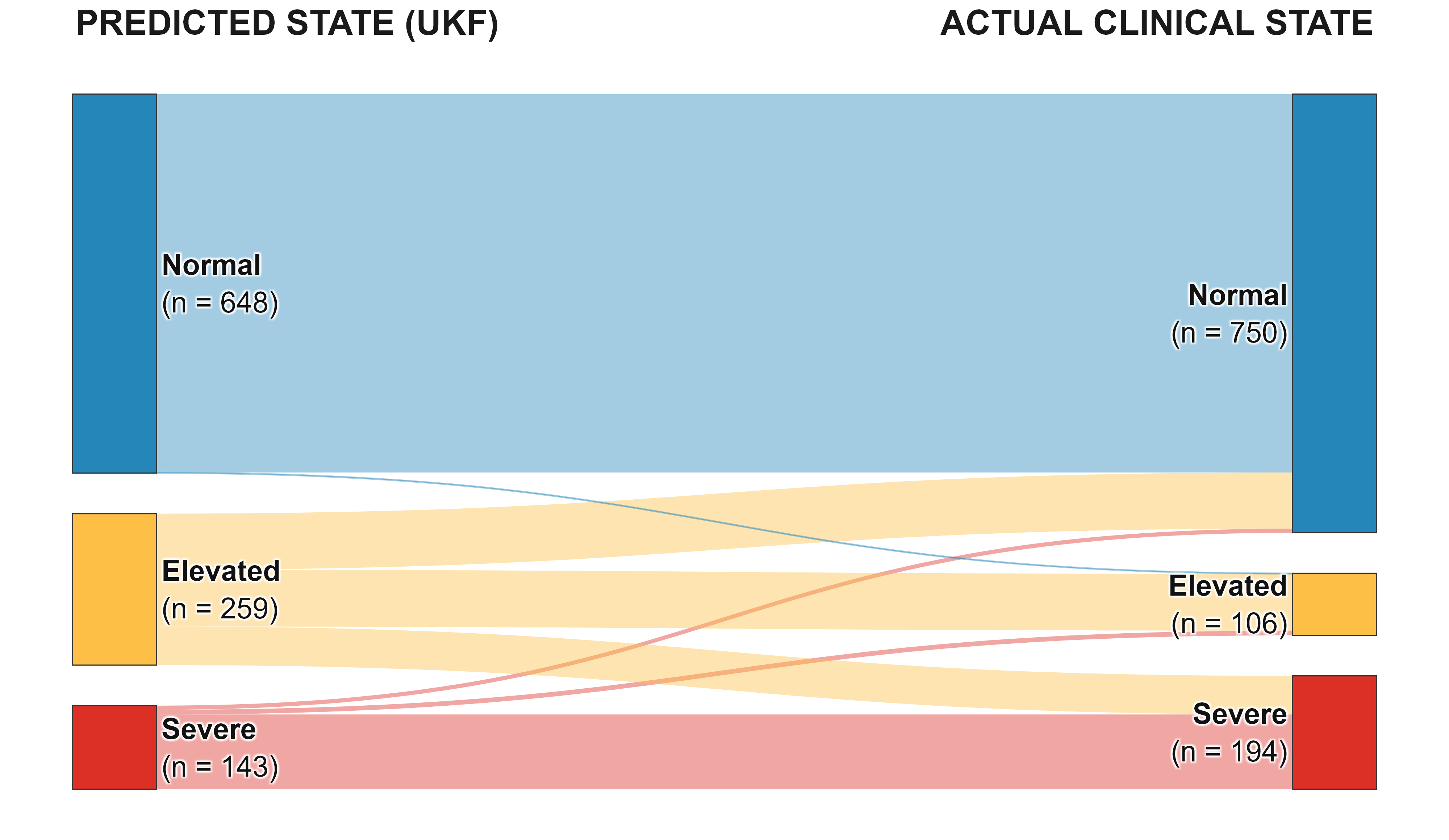}
          \caption{LV Stiffness ($Elv_{min}$)}
          \label{fig:LV_emin_aluvial_plot}
     \end{subfigure}
     \caption{\textbf{Alluvial plot of clinical biomarker recovery under large physiological variance.} The parameter ranges are defined as:
     (a) LV contractility: deflated ($<2.2\,\text{mmHg/mL}$), normal ($2.2\text{--}3.2\,\text{mmHg/mL}$), and elevated ($>3.2\,\text{mmHg/mL}$). (b) LV stiffness: normal ($<0.1\,\text{mmHg/mL}$), elevated ($0.1\text{--}0.18\,\text{mmHg/mL}$), and severely elevated ($>0.18\,\text{mmHg/mL}$). Measurement noise is 2 (mmHg, ml).}
     \label{fig:aluvial_plot}
\end{figure}

The algorithm's performance in the recovery of left ventricular dysfunction biomarkers is elucidated by the alluvial plots presented in Figure \ref{fig:aluvial_plot}. Within the context of a highly perturbed, non-linear parameter space, we tried to recover both $Elv_{min}$ and $Elv_{diff}$. 

Figure \ref{fig:LV_ediff_aluvial_plot} illustrates the classification of LV Contractility ($Elv_{diff}$), where the model demonstrates a high degree of sensitivity in distinguishing between `Deflated', `Normal', and `Elevated' states. The algorithm correctly predicts elevated ($Elv_{diff}$) 96.3\% of the time. It correctly predicts normal and deflated elastance 99.1\% and 91.9\% of virtual patients, respectively. 

Similarly, Figure \ref{fig:LV_emin_aluvial_plot} details the recovery of LV Stiffness ($Elv_{min}$), effectively categorising phenotypes into `Normal Baseline', `Elevated', and `Severely Elevated' clinical states. This parameter affects the ability of the chamber to passively fill under pressure. It presents a harder estimation challenge with the measurements available. The algorithm had more modest performance here correctly predicting the normal, elevated and severely elevated ($Elv_{min}$) 86.3\%, 91.5\% and 66\% of cases, respectively. However the prediction was stable, with severe misprediction of severely elevated elastance only occurring less than 1\% samples. There was a tendency to underpredict severely elevated minimum elastance, with the remaining 34\% of severe cases, being predicted as only elevated. However none were incorrectly predicted as normal.  

The prominent trend observed across both alluvial plots indicates that the algorithm maintains high specificity, even when subjected to the high haemodynamic variance inherent in the seven phenotypic archetypes. This performance is particularly noteworthy given that the estimation must contend with severe unobserved pathological variations and high-dimensional interference from 31 severely distorted auxiliary parameters. The auxiliary parameters can be considerably over 100\% away from the normal values.

\label{sec:Elastance_Biomarker_recovery_results}

\begin{figure}[!ht]
    \centering
    \includegraphics[width=0.9\textwidth]{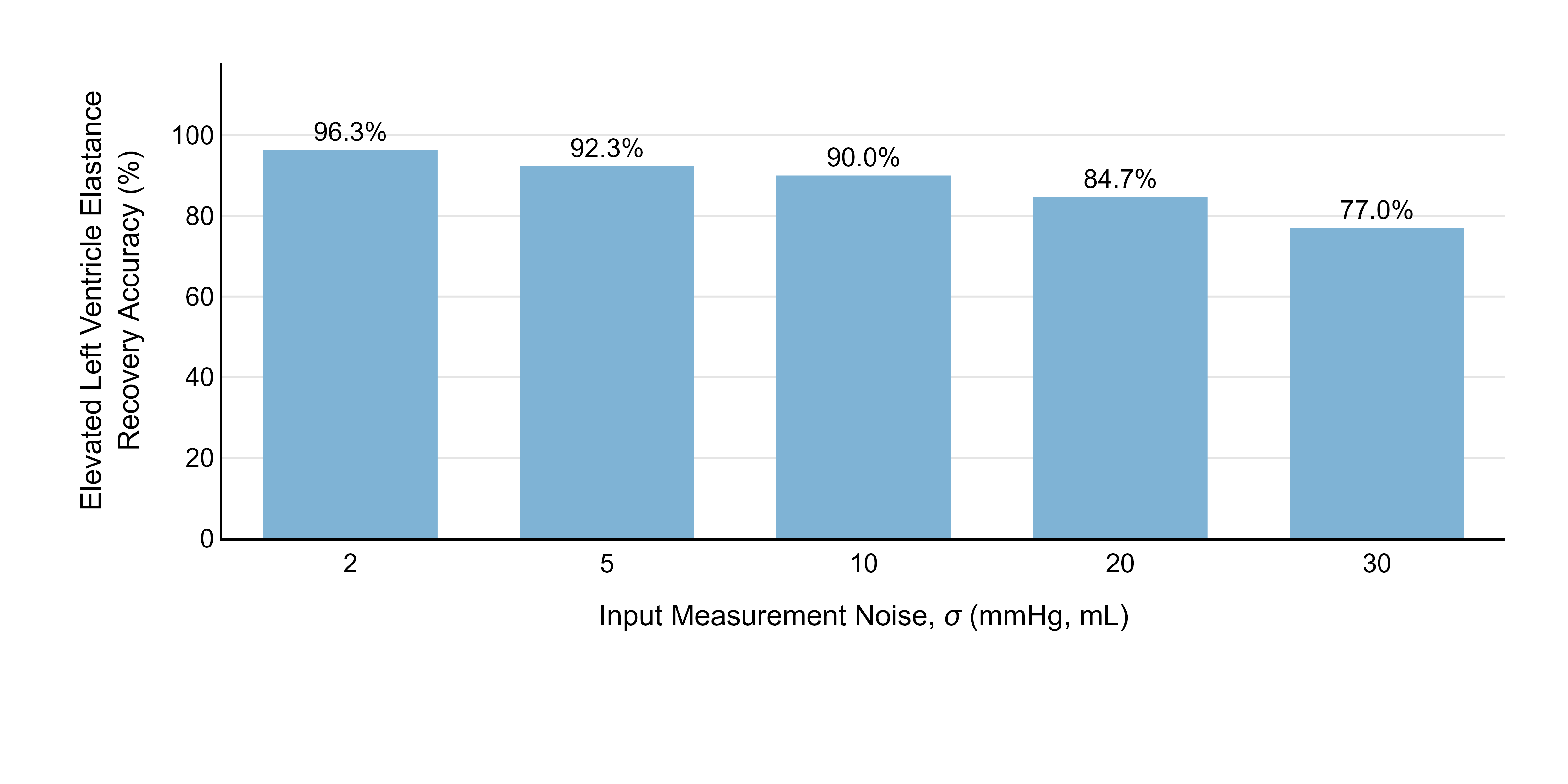}
    \caption{{\bf Bar chart showing recovery of elevated $E_{diff,lv}$ from FW-UKF, under varying levels of measurement noise.} 1050 virtual patients were evaluated for each level of measurement noise, containing the seven phenotypes.}
    \label{fig:results_elastance_recovery_noise_comparison}
\end{figure}

Next we demonstrate the algorithm's ability to recover the underlying signal in the context of increasing measurement noise. Figure \ref{fig:results_elastance_recovery_noise_comparison} shows the recovery of the elevated left ventricle elastance $E_{diff,lv}$ in the presence of increasing levels of measurement noise in the 33-parameter model. The performance of the algorithm in predicting the elevated category of $E_{diff,lv}$ decreases incrementally between 2 (mmHg, ml) and 30 (mmHg, ml) of measurement noise. At 2 (mmHg, ml) noise the algorithm predicts the right category 96.3\% of the time, at 10 (mmHg, ml) that drops to 90.0\%, finally at 30 (mmHg, ml) measurement noise that drops to 77.0\% 
\label{sec:results recovery of elv max under different measuremnt noise}

\FloatBarrier   

\section{Discussion}
\label{sec: conclusion}

The experiments demonstrate the suitability of the fixed-window unscented Kalman filter architecture for the purpose of parameter estimation, using data types that are widely available in clinic. 
To evaluate whether this architecture is suited to the clinical task, we designed a two-stage experimental pipeline utilising synthetically generated non-invasive clinical measurements: 30 Hz CMR volume traces of the left atrium and left ventricle, combined with 2 Hz peripheral cuff measurements, all corrupted with Gaussian noise. In the first experiment, the data were successfully used to recover bulk haemodynamic properties (such as stroke work and chamber pressure), enabling differentiation of four distinct clinical phenotypes (see Section \ref{sec:Results 18 parameter model whole section}). The second experiment advanced this validation by targeting the biomarkers of heart function, minimum and differential left ventricular elastance ($E_{LV,min}$ and $E_{LV,diff}$) (see Section \ref{sec:Elastance_Biomarker_recovery_results}). Crucially, this second experiment introduced intentional distortions distal to the left heart, mimicking severe complexity of the right-heart and pulmonary circulation. Despite these added complexity, the FW-UKF algorithm consistently isolated the true left-heart elastances. The strength of the FW-UKF is further demonstrated in Figure \ref{fig:results_elastance_recovery_noise_comparison} in its ability to recover true parameters despite measurements with high-levels of noise. The speed of the implementation is another strength, with a full estimation attempt taking only a second on a high-performance laptop (specifications: processor 13th Gen Intel(R) Core(TM) i7-13650HX (2.60 GHz), RAM 16.0 GB, Julia programming language), making it highly clinically deployable as an online estimation tool.

 However, several limitations must be acknowledged. First, the current validation pipeline relies on synthetic data corrupted purely by zero-mean Gaussian noise. Real-world clinical measurements--particularly 30 Hz CMR and cuff pressures--frequently suffer from non-Gaussian, structural noise, such as motion artifacts.  Future \textit{in-vivo} translation will require strategies to prevent the algorithm from misinterpreting structural noise as physiology. Second, the disease archetypes generated for this study are heuristic representations; while effective for stress-testing algorithmic robustness, they serve as examples rather than validated clinical models. Third, the current models do not yet account for complex, time-varying systemic reflexes (such as baroreceptor activation or autonomic responses) that could alter during the temporal window. A key limitation of the proposed FW-UKF algorithm is the absence of a full or quasi-sampling posterior and therefore lacks the patient-specific reliability inherent to full sampling approaches such as MCMC, though the latter is routinely many orders of magnitude more computationally expensive.

Future work could explore the current limitations of the proposed approach with more sophisticated \textit{in silico} trials. In particular quantify the effect of potential correlations in measurement noise and the effect that has on parameter uncertainty. The next phase of applying this methodology to questions of realistic clinical interest will have to also integrate a sophisticated form of subset selection, which balances identifiability as well as physiology of clinical interest.

\FloatBarrier

\section*{Research Funding Information}
A.T. is funded by the University of Sheffield PhD scholarship scheme. D.J.T received financial support from the Sheffield NIHR Biomedical Research Facility. 
X.X. and I.H. are funded by EPSRC Health Technologies Connectivity Awards (UKRI830). N.W., R.C and X.X. are funded by the UKRI EPSRC grant - Networks of Cardiovascular Digital Twins (CVD-Net, EP/Z531297/1).

\section*{Rights Retention Statement}
For the purpose of open access, the author has applied a Creative Commons Attribution (CC BY) licence 4.0 to any Author Accepted Manuscript version arising.

\bibliographystyle{plos2015}  
\bibliography{references}  

\appendix
\section{Appendix}
\label{appendix}

\subsection{The FW-UKF for Parameter Estimation}
\label{sec:modified_ukf_thornton}

The dynamical evolution of the system at time step $k-1$ is governed by the state transition function $f$ as follows:
\begin{equation}
\label{eq:state_evolution_equation}
     \mathbf{x}_{k} = f(\mathbf{x}_{k-1}, \mathbf{\theta}_{k-1}),
\end{equation}
where $\mathbf{x}$ and $\mathbf{\theta}$ denote the internal state vector and the parameter vector, respectively.

\subsubsection{Parameter-Only Estimation and Temporal Expansion}
In model personalisation problems, we focus on the estimation of the parameter vector $\mathbf{\theta} \in \mathbb{R}^p$ instead of the state vector $\mathbf{x}$. In this study, we define a temporal window $[t, t+\tau_k]$ over which multiple observations and data points are collected and concatenated into a single, high-dimensional observation vector $\mathbf{y}_{\tau_k}$.

The observation function $h$ at the temporal window $[t, t+\tau_k]$ is defined by:
\begin{align}
\label{eq:parameter_evolution}
    \mathbf{y}_{j} &= h(\mathbf{x}_{j}, \mathbf{\theta}_{j}, \mathbf{v}_{j})
\end{align}
where $\mathbf{y}$ represents the observed output vector which concatenates all observations over the defined window, $\mathbf{x} \in \mathbb{R}^m$, where $m$ is number of states, $\mathbf{v}$ is the measurement noise and $j$ is the counter for observation collections and later, for FW-UKF estimation. Note, $\tau_k$ now represents the time length between $j$ and $j+1$ and satisfies the conditions $\tau_k = b \Delta t$ where $b\in \mathbb{Z}^{+}$ and $b>>1$ (i.e., $\tau_k >> \Delta t$). 

\subsubsection{Sigma Point Generation and Prediction}
We generate $2p+1$ sigma points $\mathbf{\Theta}_i$ based on the previous \textit{a posterior} parameter estimate $\hat{\mathbf{\theta}}_{j-1 \mid j-1}$ and its error covariance $\mathbf{P}_{\tilde{\theta} \tilde{\theta} {j-1 | j-1}}$:
\begin{align*}
    \mathbf{\Theta}_{0, j-1| j-1} &= \hat{\mathbf{\theta}}_{j-1| j-1}, \\
    \mathbf{\Theta}_{i, j-1| j-1} &= \hat{\mathbf{\theta}}_{j-1| j-1} \pm \left( \sqrt{(p+\lambda)\mathbf{P}_{\tilde{\theta} \tilde{\theta} {j-1 | j-1}}  + \mathbf{\eta}_{j-1}} \right)_i,  \  \text{for} \ i=1,\cdots,p,
\end{align*}
where $\mathbf{\eta}$ represents a small amount of algorithm variation to stabilise the Cholesky decomposition in numerical computations. 
The scaling parameter $\lambda$ is defined as $\lambda = \alpha^2(p+\kappa) - p$, where $\alpha$ determines the spread of the sigma points (e.g., $10^{-1}$) and $\kappa$ is another scaling parameter to give additional flexibility for the spread of sigma points.

The \textit{a priori} parameter estimate, $\hat{\mathbf{\theta}}_{j|j-1}$, is calculated as the weighted non-linear mean of the propagated sigma points:
\begin{equation}
    \hat{\mathbf{\theta}}_{j|j-1} = \sum_{i=0}^{2p} W_i^{(m)} \mathbf{\Theta}_{i, j|j-1},
\end{equation}
where $W_i^{(m)}$ represents the mean weights, $\mathbf{\Theta}_{i, j|j-1} = \mathbf{\Theta}_{i, j-1|j-1}$. The parameter sigma points are not updated at the prediction stage, as in this experiment the parameters are not a function of the haemodynamic states or the parameters. 

The \textit{a priori} parameter covariance for the next estimation step, $\mathbf{P}_{\tilde{\theta} \tilde{\theta}, j|j-1}$, is then formulated by incorporating the covariance weights $W_i^{(c)}$ and the process noise covariance matrix $\mathbf{Q}$:
\begin{equation}
    \mathbf{P}_{\tilde{\theta} \tilde{\theta}, j|j-1} = \sum_{i=0}^{2p} W_i^{(c)} \left( \mathbf{\Theta}_{i, j|j-1} - \hat{\mathbf{\theta}}_{j|j-1} \right) \left( \mathbf{\Theta}_{i, j|j-1} - \hat{\mathbf{\theta}}_{j|j-1} \right)^T + \mathbf{Q}_j .
\end{equation}

\subsubsection{Expanded Observation and Correction}
Each sigma point $\mathbf{\Theta}_i$ is propagated through the system dynamical function and measurement function, observed over the Kalman interval $\tau_k$ which is an expanded window comparing to the conventional UKF algorithm. This expansion results in a larger predicted observation matrix $\mathbf{\mathcal{Y}}_i$ that captures the temporal morphology of the cardiac cycle.
\begin{equation}
    \mathbf{\mathcal{Y}}_{i, j|j-1} = h(\mathbf{x}_{i,j}, \mathbf{\Theta}_{i,j|j-1}), \  \text{for} \ i=0,\cdots,2p,
\end{equation}
where $\mathbf{x}_{i,j}$ represents the state vector based on the state transition function $f$ as shown in Eq.~\eqref{eq:state_evolution_equation} corresponding to each sigma point $\mathbf{\Theta}_{i,j|j-1}$. 

The predicted observation mean, $\hat{\mathbf{y}}_j$, is calculated as the weighted sum of these predicted output sigma points:
\begin{equation}
    \hat{\mathbf{y}}_{j|j-1} = \sum_{i=0}^{2p} W_i^{(m)} \mathbf{\mathcal{Y}}_{i, j|j-1}.
\end{equation}

The innovation covariance matrix $\mathbf{P}_{\tilde{y}\tilde{y}}$ and the parameter-observation cross-covariance matrix $\mathbf{P}_{\tilde{\theta}\tilde{ y}}$ are then explicitly defined as:
\begin{align}
    \mathbf{P}_{\tilde{y}\tilde{y}, j|j-1} &= \sum_{i=0}^{2p} W_i^{(c)} \left( \mathbf{\mathcal{Y}}_{i, j|j-1} - \hat{\mathbf{y}}_{j|j-1} \right) \left( \mathbf{\mathcal{Y}}_{i, j|j-1} - \hat{\mathbf{y}}_{j|j-1} \right)^T + \mathbf{R}_j, \\
    \mathbf{P}_{\tilde{\theta} \tilde{y}, j|j-1} &= \sum_{i=0}^{2p} W_i^{(c)} \left( \mathbf{\Theta}_{i, j|j-1} - \hat{\mathbf{\theta}}_{j|j-1} \right) \left( \mathbf{\mathcal{Y}}_{i, j|j-1} - \hat{\mathbf{y}}_{j|j-1} \right)^T,
\end{align}
where $\mathbf{R}_j$ is the covariance matrix of the measurement noise at the $j$th observation step $v_j$.

The parameter estimate is updated using the Kalman gain calculated at the $j$th step $\mathbf{K}_j = \mathbf{P}_{\tilde{\theta}\tilde{ y}, j|j-1} \mathbf{P}_{\tilde{y}\tilde{y}, j|j-1}^{-1}$ to be:
\begin{equation}
    \hat{\mathbf{\theta}}_{j|j} = \hat{\mathbf{\theta}}_{j|j-1} + \mathbf{K}_j (\mathbf{y}_{measured} - \hat{\mathbf{y}}_{j|j-1}),
\end{equation}
where $\mathbf{y}_{measured}$ denotes the set of sampled measurement data points within the temporal window $[t, t+\tau_k]$. 

\subsection{Parameter Minimum and Maximum Values During Estimation}

\begin{table}[htbp]
\centering
\footnotesize
\renewcommand{\arraystretch}{0.95}
\setlength{\tabcolsep}{5pt}
\caption{Initial guesses and clamping bounds for the 18p and 33p UKF models ($\tau_{\text{base}} = 0.8\,\text{s}$).}
\label{tab:ukf_param_comparison}
\begin{tabular}{llrrr@{\hspace{14pt}}rrr}
\toprule
& & \multicolumn{3}{c}{\textbf{18p Model}} & \multicolumn{3}{c}{\textbf{33p Model}} \\
\cmidrule(lr){3-5} \cmidrule(lr){6-8}
\textbf{Parameter} & \textbf{Units} & \textbf{Init.} & \textbf{Min} & \textbf{Max} & \textbf{Init.} & \textbf{Min} & \textbf{Max} \\
\midrule
\rowcolor{gray!12} \multicolumn{8}{l}{\textbf{Left Ventricle}} \\
$T$                  & s                & 0.80  & 0.64   & 0.96  & 0.80  & 0.40  & 1.60 \\
$E_{\text{diff,lv}}$ & mmHg/mL          & 2.50  & 0.25   & 10.00 & 2.70  & 0.27  & 8.10 \\
$E_{\text{min,lv}}$  & mmHg/mL          & 0.07  & 0.007  & 0.56  & 0.08  & 0.024 & 0.80 \\
$V_{0,\text{lv}}$    & mL               & 5.0   & $-10.0$& 20.0  & 9.0   & 4.5   & 22.5 \\
$T_{\text{es,lv}}$   & s                & 0.24  & 0.168  & 0.312 & 0.24  & 0.192 & 0.288 \\
$T_{\text{ep,lv}}$   & s                & 0.36  & 0.252  & 0.468 & 0.36  & 0.288 & 0.432 \\
\rowcolor{gray!12} \multicolumn{8}{l}{\textbf{Right Ventricle}} \\
$E_{\text{diff,rv}}$ & mmHg/mL          & \multicolumn{3}{c}{---} & 0.85  & 0.425 & 1.70 \\
$E_{\text{min,rv}}$  & mmHg/mL          & \multicolumn{3}{c}{---} & 0.03  & 0.003 & 0.09 \\
$V_{0,\text{rv}}$    & mL               & \multicolumn{3}{c}{---} & 35.0  & 10.5  & 280.0 \\
$T_{\text{es,rv}}$   & s                & \multicolumn{3}{c}{---} & 0.24  & 0.12  & 0.60 \\
$T_{\text{ep,rv}}$   & s                & \multicolumn{3}{c}{---} & 0.36  & 0.288 & 0.432 \\
\rowcolor{gray!12} \multicolumn{8}{l}{\textbf{Left Atrium}} \\
$E_{\text{diff,la}}$ & mmHg/mL          & 0.04  & 0.004  & 0.16  & 0.04  & 0.032 & 0.048 \\
$E_{\text{min,la}}$  & mmHg/mL          & 0.09  & 0.009  & 0.36  & 0.09  & 0.045 & 0.18 \\
$V_{0,\text{la}}$    & mL               & 3.0   & 0.3    & 12.0  & 3.0   & 0.3   & 9.0 \\
$T_{\text{es,la}}$   & s                & 0.088 & 0.062  & 0.114 & 0.088 & 0.026 & 0.704 \\
$T_{\text{ep,la}}$   & s                & 0.144 & 0.101  & 0.187 & 0.144 & 0.072 & 0.360 \\
$E_{\text{shift,la}}$& ---              & 0.85  & 0.425  & 1.02  & 0.85  & 0.68  & 1.02 \\
\rowcolor{gray!12} \multicolumn{8}{l}{\textbf{Right Atrium}} \\
$E_{\text{diff,ra}}$ & mmHg/mL          & \multicolumn{3}{c}{---} & 0.07  & 0.056 & 0.084 \\
$E_{\text{min,ra}}$  & mmHg/mL          & \multicolumn{3}{c}{---} & 0.04  & 0.02  & 0.08 \\
$V_{0,\text{ra}}$    & mL               & \multicolumn{3}{c}{---} & 10.0  & 1.0   & 30.0 \\
$T_{\text{es,ra}}$   & s                & \multicolumn{3}{c}{---} & 0.088 & 0.026 & 0.704 \\
$T_{\text{ep,ra}}$   & s                & \multicolumn{3}{c}{---} & 0.144 & 0.072 & 0.360 \\
$E_{\text{shift,ra}}$& ---              & \multicolumn{3}{c}{---} & 0.85  & 0.68  & 1.02 \\
\rowcolor{gray!12} \multicolumn{8}{l}{\textbf{Valves, Systemic \& Pulmonary Circuits}} \\
$R_{\text{mv}}$      & mmHg$\cdot$s/mL  & 0.005 & 0.0005 & 0.05  & 0.005 & 0.004   & 0.006 \\
$R_{\text{tv}}$      & mmHg$\cdot$s/mL  & \multicolumn{3}{c}{---} & 0.005 & 0.00025 & 0.10 \\
$R_{\text{ao}}$      & mmHg$\cdot$s/mL  & 0.005 & 0.0005 & 0.05  & 0.005 & 0.00025 & 0.10 \\
$C_{\text{sa}}$      & mL/mmHg          & 1.40  & 0.14   & 7.00  & 1.40  & 0.07    & 7.00 \\
$R_{\text{sys}}$     & mmHg$\cdot$s/mL  & 0.95  & 0.095  & 4.75  & 1.00  & 0.05    & 5.00 \\
$C_{\text{sv}}$      & mL/mmHg          & 25.0  & 2.5    & 125.0 & 60.0  & 30.0    & 240.0 \\
$R_{\text{sv,ret}}$  & mmHg$\cdot$s/mL  & 0.05  & 0.005  & 0.50  & 0.001 & 0.0005  & 0.004 \\
$R_{\text{pv}}$      & mmHg$\cdot$s/mL  & \multicolumn{3}{c}{---} & 0.01  & 0.005   & 0.03 \\
$C_{\text{pa}}$      & mL/mmHg          & \multicolumn{3}{c}{---} & 5.50  & 2.75    & 16.50 \\
$R_{\text{p,peri}}$  & mmHg$\cdot$s/mL  & \multicolumn{3}{c}{---} & 0.11  & 0.022   & 0.55 \\
\bottomrule
\end{tabular}
\end{table}

\FloatBarrier

\end{document}